\documentclass[11pt]{article}
\pdfoutput=1

\usepackage[margin=1.1in]{geometry}
\usepackage{amsmath,amssymb,amsthm}
\usepackage{booktabs}
\usepackage[T1]{fontenc}
\usepackage{lmodern}
\usepackage{microtype}
\usepackage{graphicx}
\usepackage{xcolor}
\usepackage{tikz}
\usetikzlibrary{arrows.meta, positioning, calc}
\definecolor{plblue}{HTML}{2B4B8C}
\definecolor{plred}{HTML}{B0303A}
\usepackage[colorlinks=true,linkcolor=blue!55!black,citecolor=blue!55!black,urlcolor=blue!55!black]{hyperref}

\newcommand{\cT}{\mathcal{T}}   
\newcommand{\cW}{\mathcal{W}}   
\newcommand{\cB}{\mathcal{B}}   
\newcommand{\cM}{\mathcal{M}}   
\newcommand{\cG}{\mathcal{G}}   
\newcommand{\cA}{\mathcal{A}}   
\newcommand{\NN}{\mathbb{N}}
\newcommand{\pkg}[1]{\boxed{#1}}
\newcommand{\act}{\rho}
\newcommand{\physread}{\medskip\noindent\textbf{Physical reading.}\ }
\DeclareMathOperator{\supp}{supp}
\numberwithin{equation}{section}

\theoremstyle{plain}
\newtheorem{theorem}{Theorem}[section]
\newtheorem{proposition}[theorem]{Proposition}
\newtheorem{lemma}[theorem]{Lemma}
\newtheorem{corollary}[theorem]{Corollary}

\theoremstyle{definition}
\newtheorem{definition}[theorem]{Definition}
\newtheorem{example}[theorem]{Example}
\newtheorem{question}[theorem]{Question}
\theoremstyle{remark}
\newtheorem{remark}[theorem]{Remark}

\title{Prime-Leaf Tree Theory\\[2mm]
\large Arithmetic as the statistical mechanics of multiplication histories}
\author{Giuseppe Barbalinardo%
\thanks{Email: \texttt{gbarbalinardo@ucdavis.edu}.
ORCID: \href{https://orcid.org/0000-0002-7829-4403}{0000-0002-7829-4403}.}\\[4pt]
\small University of California, Davis, CA, USA\\
\small Da Vinci Labs, Berkeley, CA, USA}
\date{December 2026}

\begin{document}
\maketitle

\begin{abstract}
We formulate an exact statistical mechanics of multiplication histories over the
logarithmic single-particle spectrum $\{\varepsilon_p = \log p\}$ of primes. At the
fully coarse-grained Fock level, this spectrum defines a non-interacting harmonic
boson gas (analogous to photons or harmonic crystal phonons) whose canonical
partition function is the Riemann zeta function $\zeta(\beta)$ (Julia's gas of
numbers and Bost--Connes). Here we resolve the system prior to Bose symmetrization
and prior to integrating out cubic-vertex interaction histories: a microstate is a
multiplication tree, an ordered, parenthesized binary coalescence history conserving
energy $E = \log N$ at every vertex. Forgetting history (associativity) and
symmetrizing (commutativity) are independent coarse-grainings, yielding four
exactly solvable statistical ensembles whose partition functions are functionals of
the single-particle partition function $P(\beta) = \sum_p e^{-\beta\varepsilon_p}$.
Their configurational entropies drive a strict ladder of inverse limiting (Hagedorn)
temperatures $1 < 1.3994\ldots < 1.9885\ldots < \sigma^{*} = 2.5974\ldots$. The
associative (history-forgetting) gases diverge at simple poles, whereas the tree
gases obey tree-level Dyson--Schwinger / statistical-bootstrap equations and converge
at square-root branch points ($Z_\cT(\sigma^{*}) = \tfrac12$,
$Z_\cB(\sigma_\cB) = 1$) with universal branched-polymer criticality; Delange's
Tauberian theorem gives exact asymptotics for all three nontrivial state-counting
functions. In complex inverse temperature $\beta = \sigma + it$ (equivalently
Wick-rotated real-time evolution), $P(\sigma + it)/P(\sigma)$ is the thermal survival
amplitude of the single-particle spectrum. The tree gas inherits the Riemann zeros
through $P$, while its new square-root branch points---the solutions of
$P(\beta) = \tfrac14$, zeros of the discriminant $1 - 4P$ analogous to Fisher and
Yang--Lee edge singularities---have real parts dense in $[1, \sigma^{*}]$ and carry
an exact asymptotic density in every substrip of $\operatorname{Re}\beta > 1$ given
by mode-dominance probabilities (total density $D(1) = 0.1436\ldots$). A census of
$595$ branch points in $[1.26, 2.72] \times [0.3, 5000]$ matches the box-restricted
density $D(1.26) = 0.1188\ldots$ to within $0.2\%$, exhibits narrow short-range
ordinate spacings tighter than both Poisson (integrable) and GUE (chaotic)
benchmarks, and displays a 1D quasicrystal static structure factor $S(k)$ with sharp
Bragg peaks scaling linearly with $N$ at composite-integer wavenumbers
$k = \log 2, \log 12, \log 24, \log 4, \log 6, \log 48, \ldots$ (nonlinear harmonic
mixing of prime frequencies, in sharp contrast with Riemann's prime-power-only
diffraction) over a strongly suppressed small-$k$ background. Extending $P(s)$
holomorphically across $\operatorname{Re}\, s = 1$ via M\"obius inversion certifies
$7$ additional branch points inside the critical strip
$\tfrac12 < \operatorname{Re}\, s < 1$ up to height $100$ (beginning at
$0.7539 + 7.7667i$). The Fundamental Theorem of Arithmetic appears as zero residual
configurational entropy at the harmonic Fock level, and the classical laws of
arithmetic stratify by observability on both grouped states and two-dimensional
rectangular assemblies (slicing trees with involutive transposition $(A^T)^T = A$,
whose exact area degeneracies $g_{\mathrm{slice}}(n)$ isolate primes via
$g_{\mathrm{slice}}^{\mathrm{unit}}(n) = 2C_{n-1}$). All results are reproducible
from an accompanying open-source package.
\end{abstract}



\tableofcontents

\section{Introduction}

\subsection{Multiplication before evaluation}

Ordinary arithmetic writes
\[
3 \times 2 = 6
\qquad\text{and}\qquad
1+1+1+1+1+1 = 6
\]
and identifies the left- and right-hand sides as the same integer. The starting
observation of this paper is that, prior to evaluation, multiplication and addition
build structurally different objects. Accumulating six unit quanta yields a flat
aggregate of size $6$. By contrast, forming $3 \times 2$ constructs a structured
object---three groups of two quanta, or geometrically a $3 \times 2$ rectangular
array---whereas $2 \times 3$ constructs two groups of three (a $2 \times 3$ array).
Both evaluate to $6$; neither \emph{is} the flat aggregate $6$; and they differ from
each other prior to measurement.

Statistical mechanics supplies precise terminology for this distinction: the integer
$6$ is a \emph{macrostate}, and the structured constructions that evaluate to it are
its \emph{microstates}, carrying a computable configurational entropy
$S(n) = \log g(n)$. Viewed from condensed-matter and equilibrium statistical physics,
the classical Bose gas $\zeta(\beta) = \prod_p (1 - e^{-\beta\varepsilon_p})^{-1}$
describes non-interacting harmonic modes (like photons or harmonic crystal phonons)
whose occupation numbers uniquely determine each state, leaving zero residual entropy.
Here we resolve the same spectrum at the interacting tree level, before evaluation. A
product is represented by a \emph{multiplication tree}: an unevaluated, ordered,
parenthesized history of binary cubic-vertex coalescences conserving energy
$E = \log N$ at every merge. (The grouped packings and rectangular arrays return in
\S\ref{sec:bridge}, where the distinction between flat aggregates and structured
products becomes a set of stratification theorems.) The familiar integer is recovered
only through an evaluation map, the \emph{shadow} $N$, which reads off the single
conserved quantity and discards the assembly history. From this standpoint the
classical laws of multiplication are properties of the coarse-graining map rather than
of multiplication itself: they record which distinct microstates the measurement
collapses. In the thermodynamic dictionary developed below, the primes are the
single-particle modes, an integer is a measured energy, the Riemann zeta function is
the harmonic free-boson partition function, and ordinary arithmetic is what survives
full coarse-graining.

\subsection{The dictionary}\label{sec:dictionary}

This paper is written from the perspective of equilibrium statistical mechanics
applied to the prime energy spectrum $\{\varepsilon_p = \log p\}$. Every physical
term in Table~\ref{tab:dictionary} is either an \emph{exact structural identity} (the
object on the left satisfies, verbatim, the defining equation of the object on the
right) or is explicitly flagged as analogy or imagery.

\begin{table}[ht]
\centering\small
\setlength{\tabcolsep}{3pt}
\begin{tabular}{@{}ll@{}}
\toprule
tree theory & statistical mechanics \\
\midrule
prime $p$ & a harmonic mode of energy $\varepsilon_p = \log p$ \\
multiplication tree $T \in \cT$ & cubic-vertex ($\phi^3$) coalescence history of modes \\
$\boxtimes$ (pair formation) & binary merge; on energies $E = \log N$ it is energy conservation \\
shadow $N(T)$ & the measurement: the measured integer $e^{E(T)}$ \\
left--right order kept & ordered channels, as for planar diagrams \\
parenthesization kept & interaction history retained \\
quotient by associativity & forget the history, keep the particle list: asymptotic state \\
quotient by commutativity & Bose--Einstein symmetrization \\
words $\cW$ & basis of the distinguishable (Boltzmann) Fock space \\
multisets $\cM$ & free-boson (phonon/photon) occupation numbers: Julia's gas \\
degeneracy $g(n)$; \ $S(n) = \log g(n)$ & microstate count and configurational entropy of energy $\log n$ \\
Fund.\ Thm.\ of Arithmetic & occupation-number basis has zero residual entropy: $S_\cM \equiv 0$ \\
$Z(s) = \sum N^{-s}$, \ $s = \beta$ & canonical partition function at inverse temperature $\beta$ \\
$Z = P + Z^2$ & tree-level Dyson--Schwinger / Hagedorn--Frautschi bootstrap \\
critical exponents $\sigma$ & inverse limiting (``Hagedorn'') temperatures $\beta_H$ \\
$P(\sigma + it)/P(\sigma)$ & single-particle thermal survival (Loschmidt) amplitude at time $t$ \\
solutions of $P(s) = \tfrac14$ & complex-temperature branch points (discriminant zeros; Fisher-type) \\
grouped quantities $\cG$ & states of hierarchically clustered matter \\
the action $\act(T)$ & a process applied to states; $\boxtimes \mapsto$ composition \\
flattening $\alpha$ & the extensive observable (particle number); expectation level \\
\bottomrule
\end{tabular}
\caption{The dictionary. The ``measurement'' and ``clustered matter'' rows are
imagery; the limiting temperature carries Hagedorn's name where cited in the text;
and the solutions of $P(s)=\tfrac14$ are square-root branch points of $Z_\cT$
(zeros of its discriminant $1-4P$, where $Z_\cT=\tfrac12\neq 0$), analogous to
Fisher and Yang--Lee edge singularities rather than literal zeros of $Z_\cT$
(which lie at $P(s)=0$). Every other row is an exact structural identity.}
\label{tab:dictionary}
\end{table}

Everything is elementary and self-contained: finite combinatorics plus one-variable
complex analysis. No theorem depends on the physical imagery.

\subsection{Results}

\begin{enumerate}
\item \textbf{The microstate space} (\S\ref{sec:trees}). The world of trees is the
free binary-tree structure $\cT$ on the set of primes; the measurement is the unique
multiplication-preserving map $N\colon \cT \to (\NN_{\ge2},\cdot)$ with $N(L_p) = p$;
energies $E = \log N$ add under combination. The interacting world has no vacuum: $1$
is not the shadow of any tree, and the empty state exists only in the Fock
description.

\item \textbf{Coarse-graining is two-dimensional} (\S\ref{sec:square}). Forgetting the
interaction history (associativity) and symmetrizing (commutativity) are
\emph{independent} operations, giving a commuting square of four state spaces
$\cT, \cW, \cB, \cM$. The Fundamental Theorem of Arithmetic says exactly that the
final corner has one microstate per macrostate. Each level carries a computable
entropy: e.g.\ $S_\cT(12) = \log 6$. The degeneracies are Catalan $\times$ multinomial
for $\cT$, multinomial for $\cW$ (OEIS A008480), a sequence for $\cB$ that restricts
to the Wedderburn--Etherington numbers on prime powers (OEIS A375120, whose formula
and program were corrected following this work), and $1$ for $\cM$. All verified
exhaustively for $n \le 20000$.

\item \textbf{Four partition functions, the temperature ladder, and Tauberian asymptotics}
(\S\ref{sec:zeta}). All
four partition functions are exact functionals of the prime zeta function $P$: the
free Bose gas $\zeta(\beta)$ (the Euler product is the textbook free-boson
computation), a geometric gas $P/(1-P)$, an Otter gas with argument-doubling
equation, and the planar tree gas obeying the self-consistency equation
$Z = P + Z^2$. Their inverse limiting temperatures $\beta_H = 1/T_H$ form a strict
ladder
\[
1 \;<\; 1.3994333287263303 \;<\; 1.9884768518009081 \;<\; \sigma^{*} = 2.5973851271346716 ,
\]
one level per layer of remembered structure (proved directly from the monotonicity of
$P$). At their limiting temperatures the tree gases converge with
$Z_\cT(\sigma^{*}) = \tfrac12$ and $Z_\cB(\sigma_\cB) = 1$ at square-root branch
points: the universal branched-polymer singularity, the same criticality that governs
planar-diagram counting in the Gaussian matrix model. The associative
(history-forgetting) gases instead have simple poles; within the four-corner family,
attainability of the limiting temperature follows the combinatorial construction each
quotient selects, geometric series against branching recursion. Combining these
singularities with Delange's Tauberian theorem establishes exact summatory
asymptotics for $g_\cW$, $g_\cT$, and $g_\cB$ (Theorem~\ref{thm:delange}). The
classical Hagedorn--Frautschi--Nahm bootstrap, transplanted onto the prime spectrum,
slots into the same family with $\beta_H = 2.1487511659\dots$ (Boltzmann counting)
and $2.3072314551\dots$ (Bose counting).

\item \textbf{Complex-temperature branch points} (\S\ref{sec:analytic}). $Z_\cT$ is
algebraic in $P$, so its complex-temperature singularities are inherited from $P$
(which carries logarithmic branch points at $\beta = \rho/k$ for nontrivial Riemann
zeros $\rho$ and squarefree $k$, absent accidental coincidences, and has the
imaginary axis as a natural boundary), together with new square-root branch points
where $P(\beta) = \tfrac14$ (zeros of the discriminant $1 - 4P$, which we call
\emph{tree zeros}). We compute and certify by the argument principle the five branch
points in $[1.26, 2.72] \times [0.3, 50]$: their ordinates recur near integer
multiples of $2\pi/\log 2$ (the lightest mode, of energy $\log 2$, sets the base
frequency), while their real parts wander and are proved to be dense in
$[1, \sigma^{*}]$ (Proposition~\ref{prop:dense}). The naive tree analogue of the
Riemann Hypothesis is therefore false, and the right question is distributional: in
every substrip of $\operatorname{Re} s > 1$ the tree zeros have an exact asymptotic
density (Theorem~\ref{thm:density}, proved via the Jessen--Tornehave theory of almost
periodic functions), with total density $D(1) = 0.1436\dots$ in
$\operatorname{Re} s > 1$ (Corollary~\ref{cor:totaldensity}). Each branch point
occurs when a single mode outshines the coherent rest, and the density is the total
dominance rate $\frac{1}{2\pi}\sum_p (\log p)\, q_p$. A census of $595$ branch
points in $[1.26, 2.72] \times [0.3, 5000]$ matches the box-restricted prediction
$D(1.26) = 0.1188\dots$ closely ($594$ predicted) and displays narrow short-range
ordinate spacings ($\mathrm{CV} = 0.259$, tighter than both Poisson and GUE), while
long-range number variance crosses above GUE for $L \ge 5$ due to truncation at
$\operatorname{Re} s = 1.26$ (\S\ref{sec:spacings}). Computing the 1D static
structure factor $S(k) = \frac{1}{N}|\sum_j e^{ikt_j}|^2$ reveals true
quasicrystal Bragg peaks scaling linearly with $N$ at smooth composite-integer
wavenumbers $k = \log 2, \log 12, \log 24, \log 4, \log 6, \log 48, \dots$
(nonlinear anharmonic sidebands of prime frequencies, unlike Riemann's
prime-power-only explicit formula) over a strongly hyperuniform small-$k$ floor
($\approx 0.082$). Continuing $P(s)$ holomorphically across $\operatorname{Re} s = 1$
certifies $10$ roots in $[0.55, 1.26] \times [0.3, 100]$ by the argument principle,
including $7$ strictly inside the critical strip $\tfrac12 < \operatorname{Re} s < 1$
starting at $0.7539 + 7.7667i$ (\S\ref{sec:critstrip}).

\item \textbf{The additive bridge and slicing geometry} (\S\ref{sec:bridge}). Trees
act as \emph{processes} on states of clustered matter (boxed heaps of unit quanta),
and the classical laws stratify by observability: associativity is invisible to the
action (exactly, because processes compose), while commutativity fails on states
and holds only in expectation, and distributivity holds only in expectation. The
primes themselves are then derivable inside the additive world: a size is composite
iff its heap can crystallize into $k \ge 2$ identical cells of $m \ge 2$ quanta;
primes are the non-crystallizable sizes. We also exhibit a two-dimensional geometric
realization via rectangular assemblies (slicing trees with horizontal join and an
involutive axis transposition $(A^T)^T = A$), proving finite area degeneracy,
enumerating the exact sequences $g_{\mathrm{slice}}^{\mathrm{unit}}(n)$ and
$g_{\mathrm{slice}}^{\mathrm{prime}}(n)$, and establishing the 2D slicing primality
criterion $g_{\mathrm{slice}}^{\mathrm{unit}}(n) = 2C_{n-1} \iff n$ prime
(\S\ref{sec:slicing}).

\item \textbf{Computational content} (\S\ref{sec:comp}). Microstate counting is
\emph{shape-blind}: every degeneracy depends only on the exponent profile of $n$, so
no counting of histories can locate primes. In the other direction, a random integer
seen at full resolution is a universal random object: a uniform Catalan tree with a
Gaussian, $\log\log x$, number of prime factors (Erd\H{o}s--Kac lifted to trees).
The interface where the theory genuinely meets the complexity of finding primes is
\emph{expression cost}: integer complexity is the first invariant here that escapes
$P$ (it distinguishes $4$ from $9$), its addition dividend $\delta(n) = A(n) - \|n\|$
is superadditive and therefore unbounded ($\delta(55^k) \ge k$), Wilson's theorem
makes primality one factorial-expression away, and the open frontier, deterministic
prime generation, is a derandomization problem that the theory maps without
shortening.
\end{enumerate}

\subsection{Relation to existing work}\label{sec:priorart}

The Fock-level reading is classical: the gas of numbers of Julia~\cite{julia},
Spector~\cite{spector}, and Bakas--Bowick~\cite{bakasbowick}, deepened by
Bost--Connes~\cite{bostconnes}, identifies $\zeta(\beta)$ with a free bosonic
partition function over the spectrum $\{\log p\}$ and locates a limiting temperature
at $\beta = 1$. In those treatments the integer is a microstate, an occupation
configuration of the Fock space; here the integer is a macrostate, the common reading
of many histories, and the finer ensembles live above the Fock description. The
statistical bootstrap and its limiting temperature are from~\cite{hagedorn,frautschi},
with the analytical solution and the square-root criticality due to Nahm~\cite{nahm};
a limiting temperature for the \emph{additive} partitions of an integer was found by
Blanchard, Fortunato, and Satz~\cite{bfs}, of which the gases here are the
multiplicative counterpart. Lee--Yang and Fisher singularities are
from~\cite{leeyang,fisher}.

On the mathematical side, the free binary-tree structure on a set and its Catalan
combinatorics are standard~\cite{stanley}; the degeneracy $g_\cT(n)$ appears as OEIS
A144757 and the ordered-factorization count as A008480~\cite{oeis}, whose extreme
values were studied by Hernane and Nicolas~\cite{hernanenicolas}. Ordered
factorizations with arbitrary parts go back to Kalm\'ar~\cite{kalmar}, with
asymptotics due to Hille~\cite{hille} and champion-number refinements by
Del\'eglise, Hernane, and Nicolas~\cite{deleglise}; Tauberian asymptotics for
Dirichlet series with algebraic-logarithmic singularities are provided by
Delange~\cite{delange}. For the prime zeta function $P(s)$, the natural boundary on
the imaginary axis is due to Landau and Walfisz~\cite{landauwalfisz}, numerical
tables and properties go back to Fr\"oberg~\cite{froberg}, and the zeros of $P(s)$
itself (as opposed to the level set $P(s) = \tfrac14$ studied here) have recently
been analyzed by Belovas, \v{C}epaityt\.e, and Sabaliauskas~\cite{belovas}. The
value distribution of almost periodic Dirichlet series goes back to Bohr--Jessen,
Weyl's mean-motion papers, Jessen--Tornehave, and Borchsenius--Jessen~\cite{bohrjessen,weylmm,jessentornehave,borchsenius}.
In \S\ref{sec:bridge}, closest in spirit to the unsymmetrized viewpoint is Loday's
\emph{arithmetree}~\cite{loday,brunoyasaki} (where trees themselves are the numbers,
rather than unevaluated histories of ordinary integers), while the two-dimensional
rectangular assemblies of \S\ref{sec:slicing} connect to two-dimensional picture
languages~\cite{giammarresi} and VLSI slicing trees~\cite{otten}.

Against this background the contributions here are: the two-dimensional
coarse-graining (the square, with the non-planar corner, its Otter equation, its
limiting temperature, and its exact Delange asymptotics); the exact critical values
$Z_\cT(\sigma^{*}) = \tfrac12$, $Z_\cB(\sigma_\cB) = 1$, and the attainability
dichotomy; the density-of-real-parts proof, exact dominance-rate formula, and
certified census for the complex-temperature branch points $P(s) = \tfrac14$; the
process/state/expectation stratification of the arithmetic laws together with the
involutive slicing-tree realization; and the internal derivation of the primes. One
caution runs through the paper: a free structure by itself carries no information
about the primes. Everything classically hard enters through the single-particle
spectrum, that is through $P(\beta)$, or through the additive bridge. What the theory
offers is a clean separation of the structural from the arithmetic, and computable
invariants in the separated layers.

\section{Multiplication trees}\label{sec:trees}

\subsection{Modes and combination histories}

\begin{definition}[Multiplication trees]\label{def:trees}
Fix the set of prime leaves $\{L_p : p \text{ prime}\}$. The set $\cT$ of
\emph{multiplication trees} is defined by the grammar
\[
T \;::=\; L_p \;\mid\; (T_1 \boxtimes T_2).
\]
Thus $\cT$ is the \emph{free binary-tree structure} on the set of primes: $\boxtimes$
is ordered-pair formation, subject to no laws whatsoever.
\end{definition}

\physread $L_p$ is one particle in the mode of energy $\varepsilon_p = \log p$. A
tree is a composite that remembers how it was assembled: $T_1 \boxtimes T_2$ is the
combination of $T_1$ and $T_2$, in that order. Examples of \emph{distinct}
microstates:
\[
L_2, \qquad
L_2 \boxtimes L_3, \qquad
L_3 \boxtimes L_2, \qquad
(L_2 \boxtimes L_3) \boxtimes L_5, \qquad
L_2 \boxtimes (L_3 \boxtimes L_5).
\]
Non-commutativity and non-associativity are not axioms we impose; they are the
absence of axioms. Keeping the left--right order is keeping the combination
channels ordered, as one does for planar diagrams of matrix-valued
fields~\cite{thooft}; keeping the parenthesization is keeping the interaction history:
which pair combined first. A multiplication tree is the parse tree of a
multiplication expression before evaluation; equivalently, a tree-level diagram built
from a single cubic vertex whose external legs are labeled by primes.

For $T \in \cT$ write $|T|$ for the number of leaves and $\mathrm{word}(T)$ for the
left-to-right sequence of leaf labels; $\supp(T)$ denotes the set of primes occurring.

\subsection{The measurement}

\begin{definition}[Shadow]\label{def:shadow}
The \emph{shadow map} $N \colon \cT \to \NN_{\ge 2}$ is defined recursively by
\[
N(L_p) = p, \qquad N(T_1 \boxtimes T_2) = N(T_1)\,N(T_2).
\]
Equivalently: $N$ is the unique multiplication-preserving map from $\cT$ to the
multiplicative semigroup $(\NN_{\ge2},\cdot)$ sending $L_p$ to $p$ (that is, the
unique map with $N(L_p)=p$ that respects $\boxtimes$).
\end{definition}

\physread Define the energy $E(T) = \log N(T)$. Then $E(L_p) = \varepsilon_p$ and
$E(T_1 \boxtimes T_2) = E(T_1) + E(T_2)$: energies add under combination
\emph{because} shadows multiply. The shadow is the measured value: the single
conserved quantity, blind to history and to order. An integer is the reading $e^{E}$
shared by many microstates, and is not itself a microstate.

\begin{remark}[No vacuum]\label{rem:nounit}
$\cT$ has no unit object and $1$ is not the shadow of any tree: the image of
$N$ is exactly $\NN_{\ge 2}$. One could freely adjoin an empty tree $I$, but then
$I \boxtimes T \neq T$ (freeness again), which buys nothing. In gas language: the
interacting world has no vacuum state; the vacuum ($n = 1$, zero energy) exists only
in the Fock description, as the empty occupation configuration
(\S\ref{sec:square}).
\end{remark}

Composite numbers are not primitive objects of this world. There is no $L_6$; the
value $6$ occurs only as the common reading of the two trees $L_2\boxtimes L_3$
and $L_3\boxtimes L_2$. Likewise $8$ is the common reading of
$(L_2\boxtimes L_2)\boxtimes L_2$ and $L_2\boxtimes(L_2\boxtimes L_2)$: distinct
formation histories, one observable. Quantifying this degeneracy is the subject of the
next section.

\section{Coarse-graining: from histories to Fock space}\label{sec:square}

\subsection{Two independent coarse-grainings}

\begin{definition}\label{def:congruences}
Let $\approx_a$ be the smallest congruence on $(\cT,\boxtimes)$ with
$(T_1\boxtimes T_2)\boxtimes T_3 \approx_a T_1\boxtimes(T_2\boxtimes T_3)$ for all
$T_i$, and $\approx_c$ the smallest congruence with
$T_1\boxtimes T_2 \approx_c T_2\boxtimes T_1$. Write
\[
\cW = \cT/\!\approx_a, \qquad
\cB = \cT/\!\approx_c, \qquad
\cM = \cT/(\approx_a \vee \approx_c).
\]
\end{definition}

\begin{figure}[t]
\centering
\begin{tikzpicture}[
  every node/.style={font=\small},
  corner/.style={draw=plblue!40, rounded corners, align=center,
                 inner sep=5pt, minimum width=44mm},
  arr/.style={-{Latex[length=2mm]}, plred, thick},
]
\node[corner] (T) at (0,3.4) {$\cT$ \; planar trees \;\; $g_\cT(12)=6$\\[2pt]
  \scriptsize$(L_2 L_2)L_3,\ (L_2 L_3)L_2,\ (L_3 L_2)L_2,$\\[-1pt]
  \scriptsize$L_2(L_2 L_3),\ L_2(L_3 L_2),\ L_3(L_2 L_2)$};
\node[corner] (W) at (7.0,3.4) {$\cW$ \; words \;\; $g_\cW(12)=3$\\[2pt]
  \scriptsize$(2,2,3),\quad (2,3,2),\quad (3,2,2)$};
\node[corner] (B) at (0,0.6) {$\cB$ \; unordered trees \;\; $g_\cB(12)=2$\\[2pt]
  \scriptsize$\{\{L_2,L_2\},L_3\},\quad \{\{L_2,L_3\},L_2\}$};
\node[corner] (M) at (7.0,0.6) {$\cM$ \; multisets \;\; $g_\cM(12)=1$\\[2pt]
  \scriptsize$\{2,2,3\} \;\xrightarrow{\;N\;}\; 12$};
\draw[arr] (T) -- node[above,black,font=\scriptsize]{forget history} (W);
\draw[arr] (B) -- node[below,black,font=\scriptsize]{forget history} (M);
\draw[arr] (T) -- node[left,black,font=\scriptsize]{symmetrize} (B);
\draw[arr] (W) -- node[right,black,font=\scriptsize]{symmetrize} (M);
\end{tikzpicture}
\caption{The coarse-graining square, shown collapsing the integer $12 = 2^2\cdot 3$.
Forgetting the interaction history (associativity, horizontal) and symmetrizing the
particles (commutativity, vertical) are independent, and commute. The number of
microstates over $12$ drops $6 \to 3 \to 1$ and $6 \to 2 \to 1$ along the two routes;
the Fundamental Theorem of Arithmetic is the statement that the final corner has
exactly one. (Here $L_a L_b$ abbreviates $L_a \boxtimes L_b$.)}
\label{fig:square}
\end{figure}
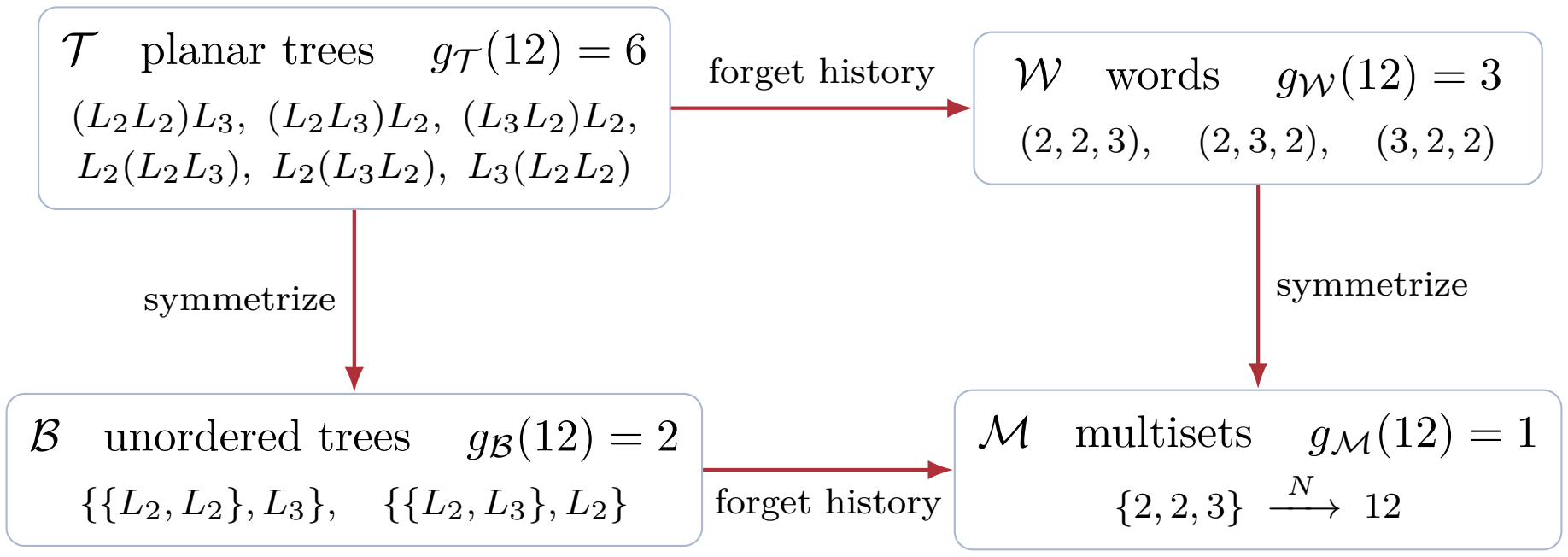

Each quotient is a familiar free object: $\cW$ is the free semigroup on the primes
(nonempty \emph{words} in primes, i.e.\ ordered prime factorizations); $\cB$ is the
free \emph{commutative} binary-tree structure (trees with unordered branches); $\cM$
is the free commutative semigroup (nonempty finite \emph{multisets} of primes). The
shadow map descends to all four corners, and the two identifications commute
(Figure~\ref{fig:square}). The shadow map of the final corner is where classical
arithmetic begins:

\begin{proposition}[FTA as exactness of the collapse]\label{prop:fta}
The induced map $N \colon \cM \to \NN_{\ge2}$ is a bijection. This statement is
equivalent to the Fundamental Theorem of Arithmetic.
\end{proposition}

\begin{proof}
Elements of $\cM$ are nonempty prime multisets $\{p_1,\dots,p_k\}$ with
$N = p_1\cdots p_k$. Surjectivity of $N$ is the existence of a prime factorization;
injectivity is its uniqueness. \end{proof}

\physread The two arrows are the two things an observer can throw away.
\emph{Forgetting the history} keeps only the ordered list of constituent particles:
an asymptotic state, with the internal dynamics integrated out.
\emph{Symmetrizing} declares the particles indistinguishable: Bose
statistics. Doing both lands in the occupation-number description: an element of
$\cM$ is exactly a configuration $(\alpha_2, \alpha_3, \alpha_5, \dots)$, a basis
vector of the symmetric Fock space over the single-particle spectrum. $\cW$, the
half-way house that keeps order but forgets history, is a basis of the full
(Boltzmann) Fock space. Proposition~\ref{prop:fta} then says that the
occupation-number description of the integers is faithful: unique factorization is
the absence of residual entropy at the Fock level.

\begin{remark}[The identifications are themselves structured]
The associativity identification is not a group action: two trees with the same word
are connected by a sequence of reassociations, and the set of parenthesizations of a
fixed word carries the \emph{Tamari lattice} structure, realized geometrically by the
associahedron~\cite{tamari}. Commutativity moves similarly generate the permutohedron.
The quotient square therefore has polytopal fibers, a refinement we do not pursue
here.
\end{remark}

\subsection{Degeneracies: the entropy of an integer}

For $n \ge 2$ with factorization $n = \prod_p p^{\alpha_p}$ write
$\Omega(n) = \sum_p \alpha_p$. For each corner $\mathcal{X}$ of the square let
\[
g_{\mathcal X}(n) = \#\{X \in \mathcal{X} : N(X) = n\},
\qquad
S_{\mathcal X}(n) = \log g_{\mathcal X}(n),
\]
the microstate count and the Boltzmann entropy of the macrostate $n$ at level
$\mathcal X$. Proposition~\ref{prop:fta} says $S_\cM \equiv 0$; the other three levels
have genuine entropy.

\begin{proposition}[Planar trees]\label{prop:gT}
\[
g_\cT(n) \;=\; C_{\Omega(n)-1}\;\frac{\Omega(n)!}{\prod_p \alpha_p!},
\qquad C_k = \frac{1}{k+1}\binom{2k}{k}.
\]
\end{proposition}

\begin{proof}
A tree with shadow $n$ has exactly $\Omega(n)$ leaves, by induction and
multiplicativity of $N$. The map $T \mapsto (\text{shape}(T), \mathrm{word}(T))$ is a
bijection from $\{T : N(T)=n\}$ to (binary tree shapes with $k=\Omega(n)$ leaves)
$\times$ (sequences of primes with product $n$). There are $C_{k-1}$
shapes~\cite{stanley} and $\Omega!/\prod \alpha_p!$ sequences (permutations of the
prime multiset). The two factors are independent: the fiber of the full collapse
$\cT \to \cM$ splits as histories $\times$ orderings.
\end{proof}

\begin{proposition}[Words]\label{prop:gW}
$g_\cW(n) = \Omega(n)!/\prod_p \alpha_p!$, with $g_\cW(p)=1$ for primes $p$ and, for
composite $n$,
\[
g_\cW(n) \;=\; \sum_{p \mid n} g_\cW(n/p).
\]
This is OEIS A008480~\cite{oeis}; see also Hernane--Nicolas~\cite{hernanenicolas}.
\end{proposition}

\begin{proposition}[Non-planar trees]\label{prop:gB}
$g_\cB$ satisfies $g_\cB(p) = 1$ and, for composite $n$,
\[
g_\cB(n) \;=\; \frac12 \sum_{\substack{d \mid n \\ 1<d<n}} g_\cB(d)\, g_\cB(n/d)
\;+\; \frac12\,[\,n \text{ is a square}\,]\; g_\cB(\sqrt n).
\]
On prime powers, $g_\cB(p^k)$ is the $k$-th Wedderburn--Etherington number
(OEIS A001190): 1, 1, 1, 2, 3, 6, 11, 23, \dots
\end{proposition}

\begin{proof}
An element of $\cB$ over composite $n$ is an unordered pair $\{B_1,B_2\}$ with
$N(B_1)N(B_2) = n$. Ordered pairs are counted by $\sum_{1<d<n} g_\cB(d)g_\cB(n/d)$;
the diagonal (possible only when $n$ is a square, both factors of shadow $\sqrt n$ and
equal as trees) is counted by $g_\cB(\sqrt n)$; unordered pairs with repetition are
(ordered $+$ diagonal)$/2$. On $p^k$ all leaves are identical and the count reduces to
unordered binary trees with $k$ indistinguishable leaves, the defining recursion of
the Wedderburn--Etherington numbers.
\end{proof}

\begin{remark}[The OEIS entry, corrected]\label{rem:newseq}
The sequence $1,1,1,1,1,1,1,1,1,1,2,\dots$ of values $g_\cB(n)$, $n \ge 2$, is
OEIS entry A375120 (``complete binary unordered tree-factorizations''; the entry
sets $a(1)=1$ by an empty-factorization convention). Its original formula and program
counted the two children as an ordered pair whenever the factor split is $(d,d)$, a
convention that disagrees with Proposition~\ref{prop:gB} first at $n=144$ (giving
$42$ where the unordered count is $41$) and disagrees with Wedderburn--Etherington
on prime powers. The verification in Appendix~\ref{app:verification} exposed the
discrepancy, and the entry was corrected following this work in July 2026, with a
table of values to $n = 10000$.
\end{remark}

For $n = 12 = 2^2\cdot 3$ (Figure~\ref{fig:square}) the four levels have
$g_\cT = C_2\cdot\tfrac{3!}{2!} = 6$, $g_\cW = 3$, $g_\cB = 2$, $g_\cM = 1$, so the
entropies are $S_\cT(12) = \log 6$, $S_\cW(12) = \log 3$, $S_\cB(12) = \log 2$, and
$0$ in Fock space. Table~\ref{tab:degeneracies} lists the three nontrivial counts for
small $n$. All
formulas and recursions of this subsection were verified against brute-force
enumeration for every $n \le 20000$ (Appendix~\ref{app:verification}).

\begin{remark}[Squarefree integers]\label{rem:squarefree}
On squarefree $n$ the three counts collapse to functions of $\omega(n)$ alone:
$g_\cT = C_{\omega-1}\,\omega!$, $g_\cW = \omega!$, and $g_\cB = (2\omega-3)!!$
(OEIS A001147). The entropy of a squarefree integer therefore measures nothing
beyond its number of prime factors; everything finer in the degeneracies is
carried by repeated primes. This is the sharpest form of the shape-blindness of
\S\ref{sec:comp}.
\end{remark}

\begin{table}[ht]
\centering\small
\begin{tabular}{@{}rrrrr@{\hspace{9mm}}rrrrr@{}}
\toprule
$n$ & $\Omega$ & $g_\cT$ & $g_\cB$ & $g_\cW$ &
$n$ & $\Omega$ & $g_\cT$ & $g_\cB$ & $g_\cW$ \\
\midrule
 2 & 1 &  1 & 1 & 1 &  20 & 3 &  6 & 2 & 3 \\
 4 & 2 &  1 & 1 & 1 &  24 & 4 & 20 & 4 & 4 \\
 6 & 2 &  2 & 1 & 2 &  27 & 3 &  2 & 1 & 1 \\
 8 & 3 &  2 & 1 & 1 &  28 & 3 &  6 & 2 & 3 \\
10 & 2 &  2 & 1 & 2 &  30 & 3 & 12 & 3 & 6 \\
12 & 3 &  6 & 2 & 3 &  32 & 5 & 14 & 3 & 1 \\
16 & 4 &  5 & 2 & 1 &  36 & 4 & 30 & 6 & 6 \\
18 & 3 &  6 & 2 & 3 &  64 & 6 & 42 & 6 & 1 \\
\bottomrule
\end{tabular}
\caption{Degeneracies over $n$ at the three structured levels (primes and other rows
with all counts $1$ omitted). Note $g_\cT = C_{\Omega-1}\cdot g_\cW$ throughout, and
$g_\cB(2^k) = 1,1,1,2,3,6$ for $k=1,\dots,6$ (Wedderburn--Etherington).}
\label{tab:degeneracies}
\end{table}

\section{Partition functions: self-consistency equations and the temperature ladder}
\label{sec:zeta}

\subsection{Four gases, four functional equations}

Write $E(X) = \log N(X)$ and let $\beta = s$ be the inverse temperature. Let
$P(s) = \sum_p p^{-s} = \sum_p e^{-s\varepsilon_p}$ denote the prime zeta function,
physically the single-particle partition function of the mode spectrum
$\{\log p\}$. For each corner
$\mathcal{X} \in \{\cT, \cW, \cB, \cM\}$ define the canonical partition function
\[
Z_{\mathcal X}(s) \;=\; \sum_{X \in \mathcal X} e^{-s E(X)}
\;=\; \sum_{X \in \mathcal X} \frac{1}{N(X)^{s}}
\;=\; \sum_{n \ge 2} \frac{g_{\mathcal X}(n)}{n^{s}}
\]
(for $\cM$ we include the empty configuration, of shadow $1$, so that
$Z_\cM = \zeta$ exactly).

\begin{theorem}[Functional equations]\label{thm:funceq}
As identities of Dirichlet series,
\begin{align}
Z_\cT(s) &= P(s) + Z_\cT(s)^2,
& Z_\cT &= \frac{1 - \sqrt{1 - 4P(s)}}{2} = \sum_{k\ge1} C_{k-1}\,P(s)^k,
\label{eq:cat}\\
Z_\cW(s) &= P(s) + P(s)\,Z_\cW(s),
& Z_\cW &= \frac{P(s)}{1-P(s)} = \sum_{k \ge 1} P(s)^k,
\label{eq:geo}\\
Z_\cB(s) &= P(s) + \tfrac12\bigl(Z_\cB(s)^2 + Z_\cB(2s)\bigr),
& Z_\cB &= 1 - \sqrt{1 - 2P(s) - Z_\cB(2s)},
\label{eq:otter}\\
Z_\cM(s) &= \zeta(s) = \prod_p \frac{1}{1-p^{-s}},
& \zeta &= \exp\Bigl(\sum_{k \ge 1} \frac{P(ks)}{k}\Bigr).
\label{eq:euler}
\end{align}
In \eqref{eq:cat} and \eqref{eq:otter} the branch of the square root is fixed by
$Z \to 0$ as $\operatorname{Re} s \to \infty$.
\end{theorem}

\begin{proof}
\eqref{eq:cat}: a tree is a leaf or an ordered pair of trees, and $N^{-s}$ is
multiplicative over $\boxtimes$, so the sum over pairs factors as $Z_\cT^2$. Solving
the quadratic and expanding gives the Catalan series.
\eqref{eq:geo}: a word is a prime or a prime followed by a word.
\eqref{eq:otter}: an element of $\cB$ is a leaf or an unordered pair
$\{B_1,B_2\}$, possibly equal; ordered pairs contribute $Z_\cB^2$, the diagonal
contributes $\sum_B N(B)^{-2s} = Z_\cB(2s)$, and unordered pairs with repetition are
half their sum, the same P\'olya computation as in Proposition~\ref{prop:gB}.
\eqref{eq:euler}: independence of the occupation numbers gives the Euler product, and
$\log \zeta(s) = \sum_p \sum_{k\ge1} p^{-ks}/k = \sum_k P(ks)/k$.
\end{proof}

\physread Each equation is a named piece of equilibrium statistical mechanics.
\emph{(\ref{eq:euler}) is the free harmonic Bose gas}: mode $p$ with occupancy $k$
costs energy $k\varepsilon_p = k \log p$, so
\[
Z_\cM(\beta) \;=\; \prod_p \sum_{k \ge 0} e^{-\beta k \log p}
\;=\; \prod_p \frac{1}{1 - p^{-\beta}} \;=\; \zeta(\beta):
\]
the Euler product is verbatim the canonical partition function of non-interacting
bosons (such as photons or harmonic crystal phonons with $\hbar\omega_q$ replaced by
$\log p$, yielding Planck's occupation $\langle n_p \rangle = (p^\beta - 1)^{-1}$):
the gas of numbers of Julia~\cite{julia}. Because harmonic modes do not interact,
their occupation numbers uniquely specify each microstate and leave zero residual
configurational entropy.
\emph{(\ref{eq:geo}) is the distinguishable-particle Boltzmann gas}: ordered
$k$-particle states without $1/k!$, the counting behind the Gibbs paradox.
\emph{(\ref{eq:cat}) is a tree-level Dyson--Schwinger / statistical-bootstrap
equation}: turning on an energy-conserving cubic vertex ($\varepsilon_1 + \varepsilon_2
= \varepsilon_3$, as in three-mode coalescence in anharmonic lattice dynamics or
zero-dimensional $\phi^3$ field theory) makes every composite either a bare mode or a
binary merge of two composites, giving $Z = P + Z^2$. This is the statistical
bootstrap of Hagedorn--Frautschi~\cite{hagedorn,frautschi} on the prime spectrum with
ordered binary vertices, whose square-root singularity at $P = \tfrac14$ is the
universal branched-polymer and Yang--Lee edge criticality.
\emph{(\ref{eq:otter}) is the Bose-symmetrized cubic-tree gas}: unordered binary
merges, with the $Z(2s)$ term supplying the exact exchange correction when the two
coalescing subtrees are identical.

\begin{remark}[One gas per statistics]\label{rem:species}
The four right-hand sides are the four classical constructions of the symbolic
method~\cite{flajolet} (sequence, multiset, planar binary tree, unordered binary
tree), each applied to the single-particle element $P$. Choosing a corner of the
square is choosing a \emph{statistics}: what to remember of order and of history.
There is one partition function per statistics, all exact functionals of
$P(s), P(2s), \dots$, and the Riemann zeta function is the Bose member of the family.
Only the multiset construction has an empty structure, which is why $n=1$ belongs to
$\zeta$ and to no other corner (Remark~\ref{rem:nounit}).
\end{remark}

\subsection{The temperature ladder}

\begin{theorem}[Inverse limiting temperatures]\label{thm:ladder}
Each series has a finite abscissa of convergence $\sigma_{\mathcal X}$, determined by
$P$:
\[
\begin{array}{llll}
\cM: & \sigma_\cM = 1 & \text{(pole of } \zeta), & Z \to \infty; \\[0.5mm]
\cW: & P(\sigma_\cW) = 1, & \sigma_\cW = 1.3994333287263303\dots, & Z \to \infty; \\[0.5mm]
\cB: & 2P(\sigma_\cB) + Z_\cB(2\sigma_\cB) = 1, & \sigma_\cB = 1.9884768518009081\dots, & Z \to 1; \\[0.5mm]
\cT: & P(\sigma^{*}) = \tfrac14, & \sigma^{*} = 2.5973851271346716\dots, & Z \to \tfrac12,
\end{array}
\]
and $1 < \sigma_\cW < \sigma_\cB < \sigma^{*}$: every remembered layer of structure
strictly raises the critical inverse temperature.
\end{theorem}

\begin{proof}
All coefficients are nonnegative, so by Landau's theorem each abscissa is located by
the rightmost real singularity. Since $P(\sigma)$ is strictly decreasing on
$(1, \infty)$ with $\lim_{\sigma\downarrow 1} P(\sigma) = \infty$ and
$\lim_{\sigma\to\infty} P(\sigma) = 0$, every level equation $P(\sigma) = c > 0$ has
a unique root in $(1,\infty)$.

For $\cW$, the geometric series $\sum_{k\ge 1} P(s)^k$ diverges at $P(\sigma_\cW) = 1$,
giving $\sigma_\cW > 1$. For $\cT$, the Catalan series $\sum_{k\ge 1} C_{k-1} P(s)^k$
has radius of convergence $\tfrac14$ in $P$; since
$C_{k-1} 4^{-k} \sim k^{-3/2}/(4\sqrt{\pi})$ is summable, the series converges at
$P(\sigma^{*}) = \tfrac14$ with value $\sum_{k\ge 1} C_{k-1}4^{-k} = \tfrac12$.
For $\cB$, equation~\eqref{eq:otter} defines $Z_\cB$ inductively along the
argument-doubling cascade (with $Z_\cB(2s)$ analytic and strictly positive on
$(1,\infty)$), and its rightmost real singularity occurs where the discriminant
$1 - 2P(s) - Z_\cB(2s)$ vanishes, at which point $Z_\cB(\sigma_\cB) = 1$: this is
Otter's criticality condition for unordered trees~\cite{otter,flajolet}.

The strict ordering $1 < \sigma_\cW < \sigma_\cB < \sigma^{*}$ follows directly from
the monotonicity of $P$ and $Z_\cB$: at $\sigma_\cB$ one has
$2P(\sigma_\cB) = 1 - Z_\cB(2\sigma_\cB) < 1$, so
$P(\sigma_\cB) < \tfrac12 < 1 = P(\sigma_\cW)$ and hence $\sigma_\cW < \sigma_\cB$.
For the upper inequality, $P(2) > 2^{-2} + 3^{-2} = \tfrac{13}{36} > \tfrac14 = P(\sigma^{*})$
implies $\sigma^{*} > 2$. Hence $2\sigma^{*} > 4$, so
$P(2\sigma^{*}) < \zeta(4) - 1 = \tfrac{\pi^4}{90} - 1 < 0.09$ and therefore
$Z_\cB(2\sigma^{*}) \le Z_\cT(2\sigma^{*}) = \tfrac12\bigl(1 - \sqrt{1 - 4P(2\sigma^{*})}\bigr)
< 2P(2\sigma^{*}) < 0.18 < \tfrac12$. Thus
$2P(\sigma^{*}) + Z_\cB(2\sigma^{*}) = \tfrac12 + Z_\cB(2\sigma^{*}) < 1
= 2P(\sigma_\cB) + Z_\cB(2\sigma_\cB)$. Because $s \mapsto 2P(s) + Z_\cB(2s)$ is
strictly decreasing on $(1, \infty)$, it follows that $\sigma_\cB < \sigma^{*}$.
The numerical values are computed to the stated precision in
Appendix~\ref{app:verification}.
\end{proof}

\physread The mechanism is Hagedorn's~\cite{hagedorn}. The number of microstates at
energy $E = \log n$ grows like $e^{\sigma_{\mathcal X} E}$ (up to powers), so the
Boltzmann sum $\sum e^{(\sigma_{\mathcal X} - \beta)E}$ diverges for
$\beta < \sigma_{\mathcal X}$: the gas has a maximal temperature
$T_H = 1/\sigma_{\mathcal X}$, the \emph{limiting temperature} (called the
\emph{Hagedorn temperature} in the hadron setting). Remembering order and history
multiplies the microstate count at each energy, raises the entropy per unit energy,
and lowers the limiting temperature:

\begin{center}
\begin{tabular}{@{}lllll@{}}
\toprule
gas & states & $\beta_H$ & $T_H = 1/\beta_H$ & transition \\
\midrule
Bose & occupation numbers & $1$ & $1$ & pole \\
Boltzmann & ordered factorizations & $1.399433\dots$ & $0.714575\dots$ & pole \\
non-planar tree & unordered histories & $1.988477\dots$ & $0.502897\dots$ & cusp, $Z_\cB \to 1$ \\
planar tree & ordered histories & $2.597385\dots$ & $0.385003\dots$ & cusp, $Z_\cT \to \tfrac12$ \\
\bottomrule
\end{tabular}
\end{center}

\begin{figure}[t]
\centering
\includegraphics[width=0.92\textwidth]{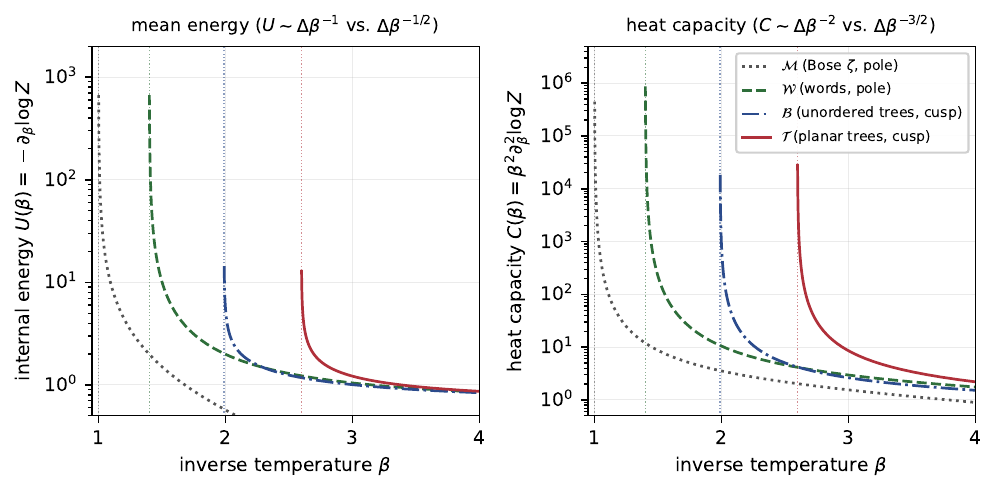}
\caption{Equilibrium thermodynamic response across all four corners of the
coarse-graining square approaching their inverse limiting temperatures
$\beta_H \in \{1, 1.3994, 1.9885, 2.5974\}$. Left: internal energy
$U(\beta) = -\partial_\beta \log Z$. Right: heat capacity
$C(\beta) = \beta^2 \partial_\beta^2 \log Z$. The associative gases ($\cM, \cW$)
diverge as simple poles ($U \sim \Delta\beta^{-1}$, $C \sim \Delta\beta^{-2}$),
whereas the cubic-tree gases ($\cB, \cT$) exhibit the softer branched-polymer cusp
exponents ($U \sim \Delta\beta^{-1/2}$, $C \sim \Delta\beta^{-3/2}$).}
\label{fig:thermo}
\end{figure}

\begin{remark}[Pole versus cusp: is the limiting temperature attainable?]
\label{rem:cusp}
The associative (history-forgetting) gases diverge at their critical point: $\zeta$
and $Z_\cW$ have simple poles ($Z_\cW$ because $P'(\sigma_\cW) = -1.7311562\dots \ne 0$).
The history-keeping (non-associative) gases converge at theirs: expanding
\eqref{eq:cat} at $\sigma^{*}$,
\[
Z_\cT(s) \;=\; \tfrac12 - \sqrt{\,|P'(\sigma^{*})|\,}\,(s-\sigma^{*})^{1/2} + O(s-\sigma^{*}),
\qquad \sqrt{|P'(\sigma^{*})|} = 0.4796402876\dots,
\]
a square-root branch point with finite value, and similarly $Z_\cB \to 1$ at
$\sigma_\cB$. The canonical ensemble exists \emph{at} $T_H$, but the mean energy and heat capacity
\begin{align*}
U(\beta) &= -\frac{\partial}{\partial \beta} \log Z_\cT(\beta)
\;\sim\; \frac{\sqrt{|P'(\sigma^{*})|}}{2\,Z_\cT(\sigma^{*})}\,(\beta - \sigma^{*})^{-1/2}, \\
C(\beta) &= \beta^2 \frac{\partial^2}{\partial \beta^2} \log Z_\cT(\beta)
\;\sim\; \frac{(\sigma^{*})^2 \sqrt{|P'(\sigma^{*})|}}{4\,Z_\cT(\sigma^{*})}\,(\beta - \sigma^{*})^{-3/2}
\end{align*}
diverge as $\beta \to \sigma^{*+}$ (compared with the steeper pole divergences
$U \sim (\beta - \beta_H)^{-1}$ and $C \sim (\beta - \beta_H)^{-2}$ in $\cM$ and
$\cW$, Figure~\ref{fig:thermo}): a continuous transition with divergent
susceptibility, rather than a divergent partition function. Whether the limiting
temperature is attainable, the classic question of the bootstrap
literature~\cite{nahm}, is decided here by the construction each quotient leaves
available: sequence-like composition gives a simple pole, branching recursion
gives the square-root schema of tree generating functions~\cite{flajolet}. Within
the four corners this split coincides with associativity; it does not extend beyond
them, and the arbitrary-arity bootstrap gases of Remark~\ref{rem:bootstrap} also
converge at a square-root branch point. The square-root branch point itself is
the universal singularity of tree and branched-polymer generating functions
(susceptibility exponent $\tfrac12$)~\cite{adj}, the same criticality that governs
planar-diagram counting in the Gaussian matrix model, where the Catalan numbers arise
as the planar moments and $\tfrac14$ is the edge of the Wigner
semicircle~\cite{bipz}.
\end{remark}

\begin{remark}[The classical bootstrap on the prime spectrum]\label{rem:bootstrap}
The historical statistical bootstrap model combines in one shot: a composite is an
input particle \emph{or an unordered cluster of $k \ge 2$ composites},
Boltzmann-weighted by $1/k!$. Its generating equation is
$G = \varphi + (e^{G} - 1 - G)$, whose square-root
singularity, first remarked by Nahm~\cite{nahm}, occurs when the input function
reaches the universal value
\[
\varphi_c \;=\; 2\log 2 - 1 \;=\; 0.3862943611\dots,
\qquad G_c = \log 2 .
\]
Evaluated on the empirical hadron spectrum, this criticality condition is what fixed
the original $T_H \approx 160$\,MeV. Transplanted onto the prime spectrum
($\varphi = P$), it gives the inverse Hagedorn temperatures
\[
\beta_H^{\mathrm{Boltz}} = 2.1487511659\dots,
\qquad
\beta_H^{\mathrm{Bose}} = 2.3072314551\dots,
\]
the Bose value arising from full multiset statistics
($G = P + \operatorname{MSET}_{\ge 2}(G)$, replacing $e^{G}$ by
$\exp\bigl(\sum_{k\ge1} G(ks)/k\bigr)$,
with criticality when $P(s) + 2\sum_{k \ge 2} G(ks)/k$ reaches $2\log2 - 1$; see
Appendix~\ref{app:verification}). Unlike the Boltzmann bootstrap, whose $1/k!$
symmetry factors produce fractional weights, the Bose bootstrap carries strictly
integer degeneracies (unordered rooted series-reduced trees with prime leaves,
restricting to OEIS A000669 on prime powers~\cite{oeis}). Both gases slot into the
same family as the four corners (same input spectrum, same square-root mechanism)
but sit off the four-corner ladder of Theorem~\ref{thm:ladder} because they admit
arbitrary-arity ($k \ge 2$) combinations rather than strictly binary joins. In
bootstrap language, the tree world $\cT$ is a binary bootstrap model whose decay
chains are fully resolved: an integer's prime factorization is its ultimate decay
inventory, and the primes are the stable particles.
\end{remark}

\begin{figure}[t]
\centering
\includegraphics[width=0.6\textwidth]{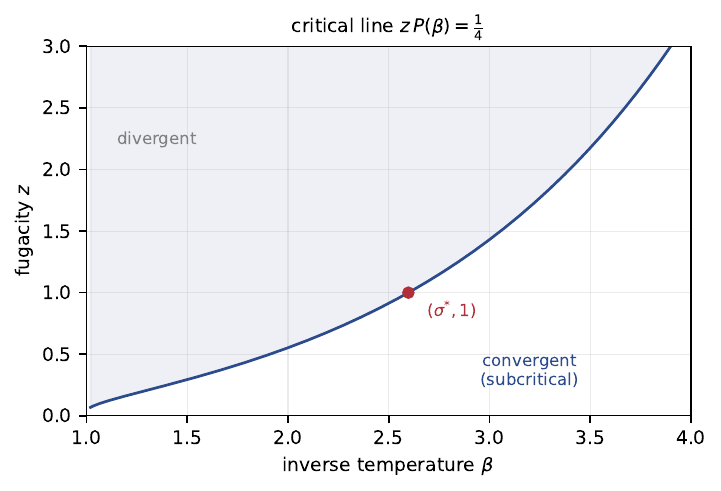}
\caption{Phase diagram of the planar tree gas with a fugacity $z$ per particle
(Remark~\ref{rem:fugacity}). The grand partition function converges below the
critical line $z\,P(\beta) = \tfrac14$ and diverges above it. The tree world $\cT$ is
the slice $z = 1$, meeting the line at the limiting temperature $\sigma^{*}$; raising
$z$ pushes the limiting temperature up without bound.}
\label{fig:phase}
\end{figure}

\begin{remark}[Fugacity and the phase diagram]\label{rem:fugacity}
Give each particle (each leaf) a fugacity $z$, that is, weight a tree by
$z^{|T|}$. The grand partition function of the planar tree gas,
$Z_\cT(s, z) = \sum_T z^{|T|} N(T)^{-s}$, satisfies the same self-consistency
equation with a rescaled input, since a tree is a leaf (weight $z\,p^{-s}$) or a pair:
\[
Z_\cT(s, z) = z\,P(s) + Z_\cT(s, z)^2,
\qquad
Z_\cT(s, z) = \frac{1 - \sqrt{1 - 4z\,P(s)}}{2}.
\]
The limiting temperature becomes $z$-dependent: convergence holds up to the
\emph{critical line}
\[
z\, P(\beta) = \tfrac14
\]
in the $(\beta, z)$ quarter-plane, which passes through $(\sigma^{*}, 1)$ and, as $z$
grows, sweeps the limiting temperature to arbitrarily high values (Figure~\ref{fig:phase}).
The tree world $\cT$ is the slice $z = 1$. Fugacity thus turns the single Hagedorn
point of \S\ref{sec:zeta} into a one-parameter family, and the same substitution
$P \mapsto zP$ carries every result of \S\ref{sec:analytic} along the line: the
complex-temperature zeros of the grand gas are the solutions of $z\,P(s) = \tfrac14$,
a level set of $P$ at a tunable height. The physical zeros ($z=1$, level $\tfrac14$)
are one horizontal cut through the value-distribution theory of $P$ developed there.
\end{remark}

\begin{theorem}[Summatory asymptotics via Delange's theorem]\label{thm:delange}
As $x \to \infty$,
\begin{align}
\sum_{n \le x} g_\cW(n) &\sim c_\cW \, x^{\sigma_\cW},
& c_\cW &= \frac{1}{\sigma_\cW |P'(\sigma_\cW)|} = 0.412773\dots, \label{eq:asympW}\\
\sum_{n \le x} g_\cT(n) &\sim c_\cT \, \frac{x^{\sigma^{*}}}{(\log x)^{3/2}},
& c_\cT &= \frac{\sqrt{|P'(\sigma^{*})|}}{2\sqrt{\pi}\,\sigma^{*}} = 0.0520924\dots, \label{eq:asympT}\\
\sum_{n \le x} g_\cB(n) &\sim c_\cB \, \frac{x^{\sigma_\cB}}{(\log x)^{3/2}},
& c_\cB &= \frac{\sqrt{2|P'(\sigma_\cB)| + 2|Z_\cB'(2\sigma_\cB)|}}{2\sqrt{\pi}\,\sigma_\cB}
= 0.151802\dots \label{eq:asympB}
\end{align}
\end{theorem}

\begin{proof}
By Lemma~\ref{lem:strict} below, $|P(\sigma + it)| < P(\sigma)$ for all $\sigma > 1$
and $t \neq 0$.

For \eqref{eq:asympW}, $Z_\cW(s) = P(s)/(1 - P(s))$ is analytic on the closed
half-plane $\operatorname{Re} s \ge \sigma_\cW$ except for a simple pole at
$s = \sigma_\cW$ with residue $1/|P'(\sigma_\cW)|$, since
$|P(\sigma_\cW + it)| < P(\sigma_\cW) = 1$ for $t \ne 0$. The Wiener--Ikehara
theorem gives \eqref{eq:asympW}.

For \eqref{eq:asympT}, differentiate \eqref{eq:cat} to obtain the nonnegative-coefficient
Dirichlet series
\[
-Z_\cT'(s) \;=\; \sum_{n \ge 2} \frac{g_\cT(n)\log n}{n^{s}}
\;=\; \frac{-P'(s)}{\sqrt{1 - 4P(s)}}.
\]
For $t \ne 0$, $|4P(\sigma^{*} + it)| < 4P(\sigma^{*}) = 1$, so $-Z_\cT'(s)$ extends
analytically to every point of the boundary line $\operatorname{Re} s = \sigma^{*}$
other than $s = \sigma^{*}$. Near $s = \sigma^{*}$, expanding
$1 - 4P(s) = 4|P'(\sigma^{*})|(s - \sigma^{*}) + O\bigl((s-\sigma^{*})^2\bigr)$ gives
\[
-Z_\cT'(s) \;=\; \frac{\sqrt{|P'(\sigma^{*})|}}{2}\,(s - \sigma^{*})^{-1/2} + h_\cT(s),
\]
where $h_\cT$ is analytic in a neighborhood of $\sigma^{*}$ (indeed the singular part
is purely a half-integer power series in $s - \sigma^{*}$). Applying Delange's
Tauberian theorem~\cite{delange} to $-Z_\cT'(s)$ yields
\[
S_\cT^{\log}(x) \;=\; \sum_{n \le x} g_\cT(n)\log n
\;\sim\; \frac{\sqrt{|P'(\sigma^{*})|}}{2\,\sigma^{*}\,\Gamma(\tfrac12)}\,
\frac{x^{\sigma^{*}}}{(\log x)^{1/2}}
\;=\; c_\cT\,\frac{x^{\sigma^{*}}}{(\log x)^{1/2}}.
\]
Partial summation then gives
\[
\sum_{n \le x} g_\cT(n)
\;=\; \frac{S_\cT^{\log}(x)}{\log x}
+ \int_2^x \frac{S_\cT^{\log}(u)}{u(\log u)^2}\,du
\;\sim\; c_\cT\,\frac{x^{\sigma^{*}}}{(\log x)^{3/2}},
\]
since the integral is $O\bigl(x^{\sigma^{*}}(\log x)^{-5/2}\bigr)$.

For \eqref{eq:asympB}, let $F(s) = 1 - 2P(s) - Z_\cB(2s)$. On
$\operatorname{Re} s = \sigma_\cB$ with $t \ne 0$, Lemma~\ref{lem:strict} and the
nonnegativity of the Dirichlet coefficients of $Z_\cB$ give
\[
\bigl|2P(\sigma_\cB + it) + Z_\cB(2\sigma_\cB + 2it)\bigr|
\;\le\; 2|P(\sigma_\cB + it)| + Z_\cB(2\sigma_\cB)
\;<\; 2P(\sigma_\cB) + Z_\cB(2\sigma_\cB) \;=\; 1,
\]
so $F(\sigma_\cB + it) \ne 0$. Hence
$-Z_\cB'(s) = F'(s)\big/\bigl(2\sqrt{F(s)}\bigr)$ is analytic on
$\operatorname{Re} s = \sigma_\cB \setminus \{\sigma_\cB\}$ with
$F'(\sigma_\cB) = 2|P'(\sigma_\cB)| + 2|Z_\cB'(2\sigma_\cB)| > 0$ and
$-Z_\cB'(s) = \tfrac12 \sqrt{F'(\sigma_\cB)}\,(s-\sigma_\cB)^{-1/2} + h_\cB(s)$ near
$\sigma_\cB$. Delange's theorem and partial summation yield \eqref{eq:asympB}.
\end{proof}

\begin{remark}[Individual extremes and Kalm\'ar's count]\label{rem:growth}
Individual degeneracies can be extreme: along $n = 2^k$,
$g_\cT(n) = C_{k-1} \asymp n^{2}/(\log n)^{3/2}$, so the number of microstates over a
single integer can approach its square. (Kalm\'ar's classical
count~\cite{kalmar,hille,deleglise} of ordered factorizations into arbitrary parts
$\ge 2$, with exponent $\rho = 1.7286\dots$ solving $\zeta(\rho) = 2$, sits between
the Boltzmann and non-planar levels because it permits composite parts.) The
constants $c_\cW, c_\cT, c_\cB$ of Theorem~\ref{thm:delange} are checked numerically
against brute-force partial sums to $x = 200000$ in Appendix~\ref{app:verification}.
\end{remark}

\section{Complex-temperature singularities of the arithmetic gas}\label{sec:analytic}

Lee and Yang showed that phase transitions are governed by the complex-plane
singularities of a partition function, in complex fugacity for them and in complex
temperature for Fisher~\cite{leeyang,fisher}. We now locate the complex-temperature
singularities of the tree gas. Since $Z_\cT = \tfrac12(1 - \sqrt{1-4P})$ is an
\emph{algebraic} function of $P$, they come in exactly two kinds: those inherited from
the single-particle input $P$, and the new square-root branch points where the
discriminant $1 - 4P$ vanishes (analogous to Fisher and Yang--Lee edge singularities;
on the principal sheet, literal zeros of $Z_\cT$ occur instead at $P(s) = 0$, a locus
recently studied in~\cite{belovas}).

\subsection{What the gas inherits: the Riemann zeros}

The prime zeta function continues to the right half-plane by M\"obius inversion of
\eqref{eq:euler}:
\begin{equation}\label{eq:Pcont}
P(s) \;=\; \sum_{k \ge 1} \frac{\mu(k)}{k}\, \log \zeta(ks),
\qquad \operatorname{Re} s > 0,
\end{equation}
valid off the singular set~\cite{froberg}. Equation~\eqref{eq:Pcont} shows that $P$
has logarithmic branch points at $s = 1/k$ (from the pole of $\zeta$) and at
$s = \rho/k$ for nontrivial zeros $\rho$ of $\zeta$, in both cases for squarefree $k$
only (since terms with $\mu(k) = 0$ are absent from~\eqref{eq:Pcont}), absent
accidental coincidences $\rho/k = \rho'/m$ between distinct squarefree $k, m$ whose
weighted residues cancel (for $k=1$, no other $\zeta(ms)$ vanishes at $\rho$ under
the Riemann Hypothesis). These singularities cluster along the imaginary axis, which
is a natural boundary (Landau--Walfisz~\cite{landauwalfisz}). Two consequences:

\begin{enumerate}
\item Lifting arithmetic to trees does not dissolve the Riemann Hypothesis. The
zeros of $\zeta$ reappear, relocated, inside $Z_\cT$ as branch points at $\rho/k$.
Where the Hilbert--P\'olya program seeks a Hamiltonian whose \emph{spectrum} is the
Riemann zeros~\cite{berrykeating}, the arithmetic gas offers the complementary
picture: the zeros enter as singularities of the single-particle input, while the gas
contributes its own critical singularities on top, and those are computable.
\item No one-variable partition function of this family can contain more analytic
information than $P$ itself. Genuinely new invariants must either weight the
\emph{shape} of histories (two-variable partition functions,
Problem~\ref{prob:twovar}) or couple to the additive world (\S\ref{sec:bridge}).
\end{enumerate}

\subsection{The new singularities: tree zeros}

The new singularities of $Z_\cT$ are the solutions of
\begin{equation}\label{eq:treezero}
P(s) = \tfrac14,
\end{equation}
square-root branch points of $Z_\cT$ where $Z_\cT(s) = \tfrac12$. As shorthand we
call them \emph{tree zeros} (they are the zeros of the discriminant $1 - 4P$). On the
real axis there is exactly one, $\sigma^{*}$, since $P$ is strictly decreasing there.
Off the axis:

\begin{lemma}\label{lem:strict}
For $\sigma > 1$ and $t \neq 0$, $|P(\sigma + it)| < P(\sigma)$.
\end{lemma}

\begin{proof}
By the triangle inequality, $|\sum_p p^{-\sigma} p^{-it}| \le \sum_p p^{-\sigma}$
with equality if and only if all $p^{-it}$ share a common phase, that is,
$t\log(p/2) \in 2\pi\mathbb{Z}$ for every odd prime $p$. For $t \neq 0$ this fails
already on $p \in \{2, 3, 5\}$: if $t\log(3/2) = 2\pi m$ and $t\log(5/2) = 2\pi n$
with $m, n \in \mathbb{Z} \setminus \{0\}$, then $(3/2)^n = (5/2)^m$, i.e.\
$3^n 2^{m-n} = 5^m$, contradicting unique factorization.
\end{proof}

\begin{proposition}\label{prop:strip}
Every non-real tree zero in $\operatorname{Re} s > 1$ satisfies
$\operatorname{Re} s < \sigma^{*}$.
\end{proposition}

\begin{proof}
If $\sigma \ge \sigma^{*}$ and $t \neq 0$ then
$|P(\sigma+it)| < P(\sigma) \le P(\sigma^{*}) = \tfrac14$.
\end{proof}

In the opposite direction, the tree zeros fill out the entire width of the strip
$(1, \sigma^{*})$:

\begin{proposition}[Density of real parts in {$[1, \sigma^{*}]$}]\label{prop:dense}
The set $\{\operatorname{Re} s : P(s) = \tfrac14,\ \operatorname{Re} s > 1\}$ is
dense in $[1, \sigma^{*}]$. In particular, tree zeros accumulate at every point of
the line $\operatorname{Re} s = 1$.
\end{proposition}

\begin{proof}
Fix any $\sigma_0 \in (1, \sigma^{*})$ and any $\varepsilon \in (0, \sigma_0 - 1)$.
Let $p_1 < p_2 < \cdots$ be the primes, and set $s_k = \sum_{j=1}^k p_j^{-\sigma_0}$
($s_0 = 0$), so $s_k \uparrow P(\sigma_0) > \tfrac14$. Let $m \ge 1$ be the smallest
index with $s_m \ge \tfrac12 P(\sigma_0)$, and choose $k \in \{m-1, m\}$ (with $k=1$
if $m=1$) minimizing $|2s_k - P(\sigma_0)|$. Put $A = \{p_1, \dots, p_k\}$,
$B = \mathbb{P} \setminus A$, $S_A = \sum_{p \in A} p^{-\sigma_0} = s_k$, and
$S_B = \sum_{p \in B} p^{-\sigma_0} = P(\sigma_0) - s_k$. We claim that
$|S_A - S_B| < \tfrac14$:
\begin{itemize}
\item If $m = 1$, then $2^{-\sigma_0} \ge \sum_{p \ge 3} p^{-\sigma_0}$. Since
$\sum_{p \ge 3} (2/p)^{\sigma}$ is strictly decreasing in $\sigma$ and exceeds $1$
at $\sigma = 1.75$ (already $\sum_{3 \le p \le 500} p^{-1.75} > 0.305 > 0.298 > 2^{-1.75}$),
we must have $\sigma_0 > 1.75$. Using $\sigma_0 < \sigma^{*} < 2.6$, we obtain
$0 \le S_A - S_B < 2^{-1.75} - 3^{-2.6} - 5^{-2.6} < 0.225 < \tfrac14$.
\item If $m = 2$, then either $\sigma_0 > \log 4 / \log 3 = 1.2618\dots$, in which
case the closer of $s_1, s_2$ to $\tfrac12 P(\sigma_0)$ satisfies
$|S_A - S_B| = |2s_k - P(\sigma_0)| \le s_2 - s_1 = 3^{-\sigma_0} < \tfrac14$;
or $\sigma_0 \le 1.27$. In the latter case $2s_2(\sigma_0) - P(\sigma_0) \ge 0$, and
$3^{\sigma}(2s_2(\sigma) - P(\sigma)) = (3/2)^{\sigma} + 1 - \sum_{p \ge 5} (3/p)^{\sigma}$
is strictly increasing in $\sigma$, whence
$0 \le |S_A - S_B| \le 2s_2(\sigma_0) - P(\sigma_0) < 3^{-1}\cdot 3^{1.27}(2s_2(1.27) - P(1.27))
< 0.055 < \tfrac14$.
\item If $m \ge 3$, then the closer of $s_{m-1}, s_m$ to $\tfrac12 P(\sigma_0)$
satisfies $|S_A - S_B| \le p_m^{-\sigma_0} \le 5^{-\sigma_0} < \tfrac15 < \tfrac14$.
\end{itemize}
Since $|S_A - S_B| < \tfrac14 < P(\sigma_0) = S_A + S_B$, the three lengths
$S_A, S_B, \tfrac14$ form a non-degenerate triangle, so there exist
$\theta_A, \theta_B \in \mathbb{R}$ with
$S_A e^{i\theta_A} + S_B e^{i\theta_B} = \tfrac14$. Define the analytic function
\[
g(s) \;=\; e^{i\theta_A}\sum_{p \in A} p^{-s} + e^{i\theta_B}\sum_{p \in B} p^{-s} - \tfrac14
\qquad (\operatorname{Re} s > 1).
\]
Then $g(\sigma_0) = 0$, while $\lim_{\sigma\to\infty} g(\sigma) = -\tfrac14 \ne 0$,
so $\sigma_0$ is an isolated zero of $g$. Shrinking $\varepsilon > 0$ if necessary,
we have $\delta := \min_{|s - \sigma_0| = \varepsilon} |g(s)| > 0$. Partition
$B = B_{\mathrm{fin}} \sqcup B_{\mathrm{tail}}$ with $B_{\mathrm{fin}}$ finite and
$\sum_{p \in B_{\mathrm{tail}}} p^{-(\sigma_0 - \varepsilon)} < \delta/4$.
Because $\{\log p : p \in A \cup B_{\mathrm{fin}}\}$ is linearly independent over
$\mathbb{Q}$, Kronecker's theorem supplies arbitrarily large $t \in \mathbb{R}$ such
that $|p^{-it} - e^{i\theta_A}| < \delta/(4P(\sigma_0-\varepsilon))$ for all
$p \in A$ and $|p^{-it} - e^{i\theta_B}| < \delta/(4P(\sigma_0-\varepsilon))$ for
all $p \in B_{\mathrm{fin}}$. On the circle $|s - \sigma_0| = \varepsilon$,
\[
\bigl|\bigl(P(s + it) - \tfrac14\bigr) - g(s)\bigr|
\;\le\; \frac{\delta}{4} + 2\sum_{p \in B_{\mathrm{tail}}} p^{-(\sigma_0 - \varepsilon)}
\;<\; \frac{3\delta}{4} \;<\; |g(s)|.
\]
By Rouch\'e's theorem, $P(s + it) - \tfrac14$ vanishes at some point inside
$|s - \sigma_0| < \varepsilon$, producing a tree zero $s + it$ with
$|\operatorname{Re}(s + it) - \sigma_0| < \varepsilon$.
\end{proof}

The tree zeros with $0 < t < 50$ are listed in Table~\ref{tab:zeros} (method and
argument-principle certification in Appendix~\ref{app:verification}).

\begin{table}[ht]
\centering
\begin{tabular}{@{}cllc@{}}
\toprule
$k$ & $\operatorname{Re} s$ & $\operatorname{Im} s$ & $t \big/ \tfrac{2\pi}{\log 2}$ \\
\midrule
1 & $1.54427014392$ & $10.0122461654$ & $1.105$ \\
2 & $2.14220467429$ & $17.8224730193$ & $1.966$ \\
3 & $2.24736156780$ & $27.6431435747$ & $3.050$ \\
4 & $2.15502047591$ & $35.5407136013$ & $3.921$ \\
5 & $2.39048394209$ & $45.5394484588$ & $5.024$ \\
\bottomrule
\end{tabular}
\caption{All solutions of $P(s) = \tfrac14$ in $[1.26, 2.72] \times [0.3, 50]$
(each accompanied by its complex conjugate), certified complete by direct contour
integration of the argument principle (winding number $5.0000$;
Appendix~\ref{app:verification}). Continuing $P(s)$ holomorphically left of
$\operatorname{Re} s = 1.26$ reveals three additional roots below height $50$,
including two strictly inside the critical strip $\operatorname{Re} s < 1$
(\S\ref{sec:critstrip}, Table~\ref{tab:critstrip}).}
\label{tab:zeros}
\end{table}

The ordinates stay near integer multiples of $2\pi/\log 2 = 9.0647\dots$: the
partition function is almost periodic in $\operatorname{Im}\beta$, with the
recurrence frequency set by the lightest mode, $\varepsilon_2 = \log 2$, whose
Boltzmann factor $2^{-\beta}$ dominates $P$; interference from $3^{-\beta}$ and the
later modes shifts each singularity, strongly so for $k=1$. The real parts, on the
other hand, wander across $(1, \sigma^{*})$ and are dense in $[1, \sigma^{*}]$
(Proposition~\ref{prop:dense}). A tree analogue of the Riemann Hypothesis, with all
branch points on one vertical line, is therefore false, and the right question is
distributional: with what density do the branch points fill each substrip?
Theorem~\ref{thm:density} answers this.

\subsection{The density of tree zeros}\label{sec:density}

Within the half-plane of almost periodicity the tree zeros have an exact asymptotic
density, computable from a random-phase model of the gas. That solution counts of
equations $f(s) = c$ grow linearly in $T$ in this regime is classical, going back
to Bohr and to Bohr--Jessen for $\log\zeta$~\cite{bohrjessen,borchsenius}; the
content of what follows is the exact evaluation of the density for $P$.

\begin{theorem}[Density of the complex-temperature zeros]\label{thm:density}
For $\sigma > \tfrac12$ let $X_\sigma = \sum_p p^{-\sigma} e^{i\theta_p}$ with
$(\theta_p)$ independent and uniform on $[0, 2\pi)$ (the series converges almost
surely and in $L^2$, since $\sum_p p^{-2\sigma} = P(2\sigma) < \infty$), and define
the \emph{Jensen function} and the \emph{dominance probabilities}
\[
\Phi(\sigma) = \mathbb{E}\,\log\bigl|X_\sigma - \tfrac14\bigr|,
\qquad
q_p(\sigma) = \mathbb{P}\Bigl(\,\bigl|X_\sigma - p^{-\sigma}e^{i\theta_p} -
\tfrac14\bigr| < p^{-\sigma}\Bigr).
\]
\begin{enumerate}
\item[(i)] For every $\sigma > 1$,
$\frac1T \int_0^T \log|P(\sigma + it) - \tfrac14|\,dt \to \Phi(\sigma)$ as
$T \to \infty$; $\Phi$ is convex, and $\Phi(\sigma) = \log\tfrac14$ for
$\sigma \ge \sigma^{*}$.
\item[(ii)] For $1 < \sigma_1 < \sigma_2$, the number $N_{[\sigma_1,\sigma_2]}(T)$ of
tree zeros with real part in $[\sigma_1, \sigma_2]$ and $0 < t \le T$ satisfies
\[
\frac{N_{[\sigma_1,\sigma_2]}(T)}{T} \;\longrightarrow\;
\frac{\Phi'(\sigma_2) - \Phi'(\sigma_1)}{2\pi}.
\]
\item[(iii)] $\Phi'(\sigma) = -\sum_p (\log p)\, q_p(\sigma)$. In particular the
density of tree zeros to the right of the line $\operatorname{Re} s = \sigma_1$ is
$\frac{1}{2\pi}\sum_p (\log p)\, q_p(\sigma_1)$, and $q_p(\sigma) = 0$ for
$\sigma \ge \sigma^{*}$, reproving Proposition~\ref{prop:strip}.
\end{enumerate}
\end{theorem}

The proof rests on two regularity lemmas for the random model and one imported
estimate from the theory of almost periodic functions. Throughout, $Y_\sigma$ denotes
either $X_\sigma$ or a \emph{deleted} sum $X_\sigma - p^{-\sigma}e^{i\theta_p}$, and
$f_\sigma$ denotes its density.

\begin{lemma}[Regularity of the random model]\label{lem:regularity}
Fix $\tfrac12 < \sigma_0 \le \sigma_1 < \infty$. Uniformly for
$\sigma \in [\sigma_0, \sigma_1]$:
(a) $Y_\sigma$ has a $C^\infty$ density $f_\sigma$ on $\mathbb{C}$ with
$\sup f_\sigma \le C(\sigma_0, \sigma_1)$;
(b) $\mathbb{E}\,|Y_\sigma - w|^{-\gamma} \le C'(\sigma_0, \sigma_1, \gamma)$ for
every $w \in \mathbb{C}$ and every $0 < \gamma < 2$;
(c) $\sigma \mapsto f_\sigma$ is continuous in the uniform norm, and consequently
each $q_p$ is continuous on $(\tfrac12, \infty)$.
\end{lemma}

\begin{proof}
(a) A single mode $a e^{i\theta}$ with $\theta$ uniform has characteristic function
$\mathbb{E}\, e^{i\langle \xi,\, a e^{i\theta}\rangle} = J_0(a|\xi|)$, so by
independence $\widehat{f}_\sigma(\xi) = \prod_q J_0(q^{-\sigma}|\xi|)$ over the
participating primes. With the classical bound $|J_0(x)| \le \min(1, C_0 x^{-1/2})$
and the first $K$ participating primes (all of which satisfy $q \le Q := p_{K+1}$,
even when one prime is deleted),
\[
|\widehat{f}_\sigma(\xi)| \;\le\; C_0^K\, Q^{K\sigma_1/2}\, |\xi|^{-K/2}
\qquad (|\xi| \ge 1).
\]
Taking $K = 5$ makes $\widehat{f}_\sigma$ integrable on $\mathbb{R}^2$ with a bound
uniform in $\sigma$, so Fourier inversion yields a continuous density with
$\sup f_\sigma \le (2\pi)^{-2}\|\widehat{f}_\sigma\|_{L^1}$; taking $K$ arbitrarily
large gives integrability of $|\xi|^m \widehat{f}_\sigma$ for every $m$, hence
smoothness. (b) Split at distance $1$:
$\mathbb{E}|Y_\sigma - w|^{-\gamma} \le \sup f_\sigma \int_{|z|\le1} |z|^{-\gamma}\,
dz + 1 < \infty$ since $\gamma < 2$. (c) As $\sigma' \to \sigma$ the characteristic
functions converge pointwise (each factor does, and the infinite product converges
locally uniformly by the $L^2$ tail bound), dominated by the integrable envelope of
(a); Fourier inversion turns this into uniform convergence of the densities. Then
$q_p(\sigma) = \int_{|w - 1/4| < p^{-\sigma}} f_\sigma(w)\, dw$, taken with the
deleted density, is continuous, the radius being continuous as well.
\end{proof}

\begin{lemma}[Dominance bounds]\label{lem:qbound}
Uniformly for $\sigma \ge 1$, $q_p(\sigma) \le \pi C\, p^{-2\sigma}$. Hence
$\sum_p (\log p)\, q_p(\sigma)$ converges uniformly on $[1, \infty)$ and is
continuous there.
\end{lemma}

\begin{proof}
The dominance event puts the deleted sum in a disk of radius $p^{-\sigma}$, so
$q_p \le \sup f_\sigma \cdot \pi p^{-2\sigma}$, with
Lemma~\ref{lem:regularity}(a) applied on $[1, \sigma^{*}+1]$; for
$\sigma > \sigma^{*}$ one has $q_p = 0$ outright, as shown in step (i) below. Since
$\sum_p (\log p)\, p^{-2} < \infty$, Weierstrass gives uniform convergence, and
continuity follows from Lemma~\ref{lem:regularity}(c).
\end{proof}

\begin{lemma}[Small values; Jessen--Tornehave]\label{lem:smallvalues}
Let $f$ be uniformly almost periodic and analytic on a closed substrip of
$\operatorname{Re} s > 1$, not identically zero. Then for every interior $\sigma$,
\[
\lim_{\varepsilon \downarrow 0}\; \limsup_{T \to \infty}\;
\frac1T \int_0^T \log^{+}\!\frac{\varepsilon}{|f(\sigma + it)|}\, dt \;=\; 0 .
\]
This is Theorem~5 of Jessen--Tornehave~\cite{jessentornehave}: the means of
$\log\max(|f(\sigma+it)|, \varepsilon)$ converge, uniformly on substrips, to the
Jensen function as $\varepsilon \to 0$, which is exactly the displayed statement.
The same estimate, for $\zeta$ and its $a$-points, is carried out by Borchsenius and
Jessen~\cite{borchsenius}.
\end{lemma}

\begin{proof}[Proof of Theorem~\ref{thm:density}]
On a closed substrip of $\operatorname{Re} s > 1$ the series $P(s) - \tfrac14$
converges absolutely and uniformly, so it is a uniformly almost periodic analytic
function with frequency set $\{\log p\}$. The frequencies are linearly independent
over $\mathbb{Q}$: a rational relation $\sum_k c_k \log p_k = 0$ would give
$\prod_k p_k^{c_k} = 1$, impossible by unique factorization.

\emph{(i).} For $y \ge 2$ and $\varepsilon > 0$ put
$P_y(s) = \sum_{p \le y} p^{-s}$, let $X_{\sigma,y}$ be the correspondingly truncated
model, and let $\ell_\varepsilon(z) = \log \max(|z|, \varepsilon)$, which is
$(1/\varepsilon)$-Lipschitz in $|z|$. The function
$t \mapsto \ell_\varepsilon(P_y(\sigma+it) - \tfrac14)$ is a continuous function of
the finitely many phases $(t \log p \bmod 2\pi)_{p \le y}$, which equidistribute on
their torus by Weyl's criterion~\cite{weyl} and the linear independence above; hence
its time
average converges to $\mathbb{E}\,\ell_\varepsilon(X_{\sigma,y} - \tfrac14)$. Since
$|P - P_y| \le \sum_{p > y} p^{-\sigma} \to 0$ uniformly in $t$ and
$\mathbb{E}|X_\sigma - X_{\sigma,y}| \to 0$, letting $y \to \infty$ gives, for every
$\varepsilon > 0$,
\[
\lim_{T\to\infty} \frac1T \int_0^T
\ell_\varepsilon\bigl(P(\sigma+it) - \tfrac14\bigr)\, dt
\;=\; \mathbb{E}\,\ell_\varepsilon\bigl(X_\sigma - \tfrac14\bigr).
\]
As $\varepsilon \downarrow 0$ the right side decreases to $\Phi(\sigma)$, finite by
Lemma~\ref{lem:regularity}(b) with $\gamma = 1$; on the left,
$\ell_\varepsilon - \log|\,\cdot\,| = \log^+(\varepsilon/|\,\cdot\,|)$ is controlled
by Lemma~\ref{lem:smallvalues}. Together these give
$\frac1T \int_0^T \log|P(\sigma+it) - \tfrac14|\, dt \to \Phi(\sigma)$, the
value-distribution mechanism of Bohr and Jessen for $\log\zeta$~\cite{bohrjessen}.
For every fixed phase tuple $\theta = (\theta_p)$, the function
$s \mapsto \log|\sum_p p^{-s} e^{i\theta_p} - \tfrac14|$ is subharmonic on
$\operatorname{Re} s > 1$; integrating over the independent uniform phases yields a
subharmonic function $\Phi(\operatorname{Re} s)$ independent of $\operatorname{Im} s$,
hence convex in $\sigma$ (equivalently, $\Phi$ is the Jensen function of an almost
periodic analytic function, convex by~\cite[Theorem~7]{jessentornehave}).

For $\sigma > \sigma^{*}$, fix any prime $q$ and condition on the other phases:
writing $X_\sigma - \tfrac14 = W_q + q^{-\sigma} e^{i\theta_q}$, the pointwise bound
$|W_q| \ge \tfrac14 - (P(\sigma) - q^{-\sigma}) > q^{-\sigma}$ holds because
$P(\sigma) < \tfrac14$, and the circular mean
$\frac{1}{2\pi}\int_0^{2\pi} \log|W + a e^{i\theta}|\, d\theta = \log\max(|W|, a)$
gives $\mathbb{E} \log|X_\sigma - \tfrac14| = \mathbb{E}\log|W_q|$: deleting one mode
does not change the Jensen function. Iterating over all $p \le y$ and letting
$y \to \infty$, the remaining tail $T_y$ satisfies $|T_y - \tfrac14| \in
[\tfrac14 - \delta_y, \tfrac14 + \delta_y]$ with $\delta_y \to 0$, so
$\Phi(\sigma) = \lim_y \mathbb{E}\log|T_y - \tfrac14| = \log\tfrac14$. The same
pointwise bound shows the dominance event is empty, $q_p(\sigma) = 0$; at
$\sigma = \sigma^{*}$ both statements follow by continuity
(Lemmas~\ref{lem:regularity}(c) and \ref{lem:qbound}, and convexity for $\Phi$).

\emph{(ii)} is the Jensen formula for almost periodic functions of
Jessen--Tornehave (Theorem~7 and \S46 of~\cite{jessentornehave}), applied to
$P - \tfrac14$: when the Jensen function is differentiable at $\sigma_1$ and
$\sigma_2$, the relative frequency of zeros in the strip $(\sigma_1, \sigma_2)$
exists and equals $\bigl(\varphi'(\sigma_2) - \varphi'(\sigma_1)\bigr)/2\pi$. By (i)
the Jensen function is $\Phi$, and by (iii) below $\Phi'$ exists and is continuous
on $(1, \infty)$, so there are no exceptional points.

\emph{(iii).} Pathwise, $\sigma \mapsto X_\sigma$ is smooth for $\sigma > 1$ with
$|\partial_\sigma X_\sigma| \le \sum_p (\log p)\, p^{-\sigma} = |P'(\sigma)|$, an
absolutely convergent series. For $h \ne 0$ the difference quotients obey
\[
\Bigl|\frac{\log|X_{\sigma+h} - \tfrac14| - \log|X_\sigma - \tfrac14|}{h}\Bigr|
\;\le\; \sup_{|u| \le |h|} |P'(\sigma+u)| \cdot
\max\Bigl(\bigl|X_\sigma - \tfrac14\bigr|^{-1},\;
\bigl|X_{\sigma+h} - \tfrac14\bigr|^{-1}\Bigr)
\]
by the elementary bound $|\log x - \log y| \le |x - y|/\min(x, y) = |x-y|\max(x^{-1},y^{-1})$;
bounding the maximum by the sum and applying Lemma~\ref{lem:regularity}(b) with
$\gamma = \tfrac32$, the family of quotients is
bounded in $L^{3/2}$, hence uniformly integrable, and it converges almost surely
(the event $X_\sigma = \tfrac14$ is null). Vitali's theorem then allows
differentiation under the expectation:
\[
\Phi'(\sigma) \;=\; \mathbb{E}\, \operatorname{Re}
\frac{\partial_\sigma X_\sigma}{X_\sigma - \tfrac14}
\;=\; -\sum_p (\log p)\; \mathbb{E}\, \operatorname{Re}
\frac{p^{-\sigma} e^{i\theta_p}}{X_\sigma - \tfrac14},
\]
the exchange of sum and expectation being dominated by
$|P'(\sigma)|\,|X_\sigma - \tfrac14|^{-1}$. Average over $\theta_p$ first, holding
the other phases fixed: for $W$ with $|W| \neq a$,
\[
\frac{1}{2\pi}\int_0^{2\pi} \frac{a e^{i\theta}}{W + a e^{i\theta}}\, d\theta
\;=\;
\begin{cases} 1 & |W| < a, \\ 0 & |W| > a, \end{cases}
\]
by residues, and the boundary event $|W| = a$ has probability zero because the
deleted sum has a density (Lemma~\ref{lem:regularity}(a)). This yields
$\Phi'(\sigma) = -\sum_p (\log p)\, q_p(\sigma)$, real as it must be, and continuous
by Lemma~\ref{lem:qbound}.
\end{proof}

\begin{corollary}[Total density]\label{cor:totaldensity}
Set $D(\sigma) = \frac{1}{2\pi}\sum_p (\log p)\, q_p(\sigma)$. Then $D$ is finite
and continuous on $[1, \infty)$ and vanishes for $\sigma \ge \sigma^{*}$; for every
$\sigma_1 > 1$ the tree zeros with $\operatorname{Re} s > \sigma_1$ have asymptotic
density $D(\sigma_1)$; and as $\sigma_1 \downarrow 1$ these densities increase to
the finite limit
\[
D(1) \;=\; \frac{1}{2\pi} \sum_p (\log p)\, q_p(1) \;=\; 0.1436\ldots,
\]
which we call the \emph{total density} of the tree zeros in
$\operatorname{Re} s > 1$ (Appendix~\ref{app:verification}).
\end{corollary}

\begin{proof}
Finiteness and continuity on $[1, \infty)$ are Lemma~\ref{lem:qbound}; note that the
random model, and with it $q_p$ and $D$, is defined for all $\sigma > \tfrac12$, so
$\sigma = 1$ is an interior point for the model even though almost periodicity fails
there. For $\sigma_1 > 1$ the zeros right of $\sigma_1$ all lie in the substrip
$(\sigma_1, \sigma^{*}]$ by Proposition~\ref{prop:strip}, so
Theorem~\ref{thm:density}(ii)--(iii) gives their density as
$D(\sigma_1) - D(\sigma^{*} + 1) = D(\sigma_1)$. These densities are non-decreasing
as $\sigma_1$ decreases, by nesting, and converge to $D(1)$ by continuity. Whether
the zero count in the open half-plane $\operatorname{Re} s > 1$ is exactly linear
with slope $D(1)$ depends on how the zeros accumulate toward the boundary line,
where the continuation \eqref{eq:Pcont} takes over; that is part of
Problem~\ref{prob:zeros}.
\end{proof}

\begin{figure}[t]
\centering
\begin{tikzpicture}[scale=2.6, >={Latex[length=1.6mm]}]
  \coordinate (O) at (0,0);
  \coordinate (A) at (-0.25,0);            
  \coordinate (h1) at ($(A)+(28:0.41)$);   
  \coordinate (h2) at ($(h1)+(-52:0.24)$); 
  \coordinate (h3) at ($(h2)+(150:0.12)$); 
  \coordinate (h4) at ($(h3)+(70:0.06)$);  
  \draw[gray!45, thin, ->] (-0.42,0) -- (0.4,0) node[right,black,font=\scriptsize]{$\operatorname{Re}$};
  \draw[gray!45, thin, ->] (0,-0.28) -- (0,0.34) node[above,black,font=\scriptsize]{$\operatorname{Im}$};
  \fill[plred] (O) circle (0.012) node[below right,black,font=\scriptsize]{origin};
  \fill[black] (A) circle (0.012) node[below,font=\scriptsize]{$-\tfrac14$};
  \draw[plblue, very thick, ->] (A) -- (h1) node[midway,above,font=\scriptsize]{$2^{-\sigma}$};
  \draw[plblue!70, thick, ->] (h1) -- (h2) node[midway,right,font=\scriptsize]{$3^{-\sigma}$};
  \draw[plblue!55, thick, ->] (h2) -- (h3) node[midway,above,font=\scriptsize]{$5^{-\sigma}$};
  \draw[plblue!45, thick, ->] (h3) -- (h4) node[midway,left,font=\scriptsize]{$7^{-\sigma}$};
  \fill[plblue] (h4) circle (0.012) node[above right,font=\scriptsize]{tip $= P(s)-\tfrac14$};
\end{tikzpicture}
\caption{The value $P(s) - \tfrac14$ at $s = \sigma + it$ as a chain of vectors from
$-\tfrac14$, the $p$-th of length $p^{-\sigma}$ rotating at speed $\log p$ as $t$
runs. A tree zero is a moment the tip hits the origin. When one hand
($2^{-\sigma}$ here) exceeds the anchored sum of the rest, it alone controls the
winding and forces one zero per turn; the density of zeros is the total rate of such
dominance, $\frac{1}{2\pi}\sum_p (\log p)\, q_p$ (Theorem~\ref{thm:density}).}
\label{fig:hands}
\end{figure}
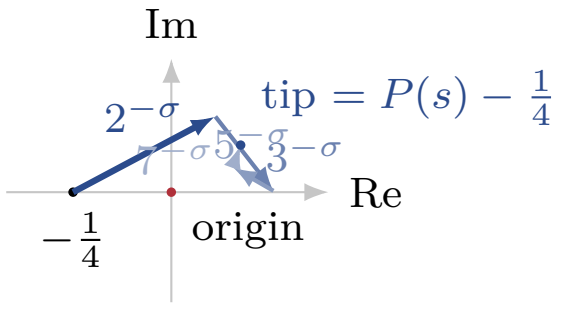

\physread Fix an inverse temperature $\sigma > 1$ and let real time $t$ run under the
Wick rotation $s = \sigma + it$. Normalized by $P(\sigma)$, the ratio
$P(\sigma + it)/P(\sigma) = \sum_p w_p e^{-it\varepsilon_p}$ (with Boltzmann weights
$w_p = p^{-\sigma}/P(\sigma)$ and energies $\varepsilon_p = \log p$) is the
single-particle \emph{thermal survival amplitude} (Loschmidt amplitude) of the prime
spectrum. Geometrically, $P(\sigma + it) - \tfrac14$ is a chain of clock hands
anchored at $-\tfrac14$, one per mode, the $p$-hand of length $p^{-\sigma}$ turning
at angular frequency $\varepsilon_p = \log p$ (Figure~\ref{fig:hands}). Because the
mode frequencies are rationally independent, unlike a periodic crystal there are no
exact temporal revivals; instead the phase vector evolves ergodically on the
infinite-dimensional torus. A tree zero is a moment when the tip reaches the origin.
Whenever one hand is longer than the anchored sum of all the others it drags the tip
once around the origin per revolution, forcing one zero: this is the event $q_p$
measures. At $\sigma = 1.30$
the hands have lengths $2^{-1.3} = 0.41$, $3^{-1.3} = 0.24$, $5^{-1.3} = 0.12,
\dots$, and $q_2 = 0.623$, $q_3 = 0.148$, $q_5 = 0.042$, $q_7 = 0.017$; weighted by
speed the lightest hand accounts for only $59\%$ of the zeros, which is why the
density exceeds the naive one-per-period guess $\log 2/(2\pi) = 0.1103$. This is
the classical mean-motion problem of celestial mechanics: a hand exceeding the
anchored sum of the rest is what Lagrange called a \emph{preponderant term}
(see~\cite{weylmm} and the introduction of~\cite{jessentornehave}), and the
Jessen--Tornehave theory is the problem's solution.

\begin{figure}[t]
\centering
\includegraphics[width=0.49\textwidth]{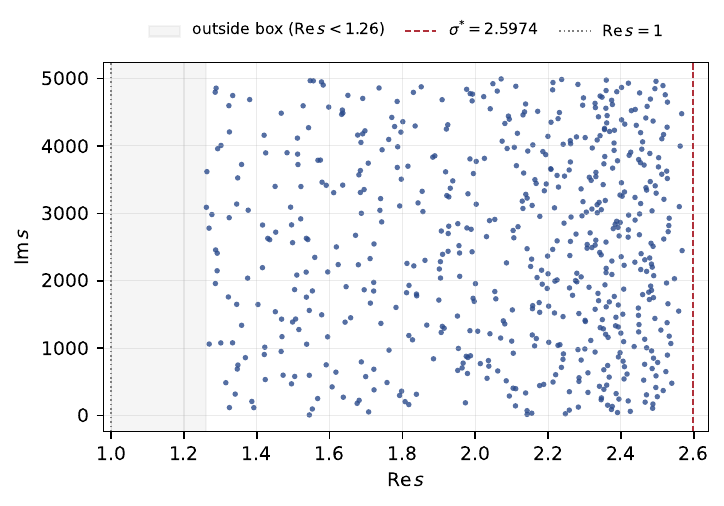}\hfill
\includegraphics[width=0.49\textwidth]{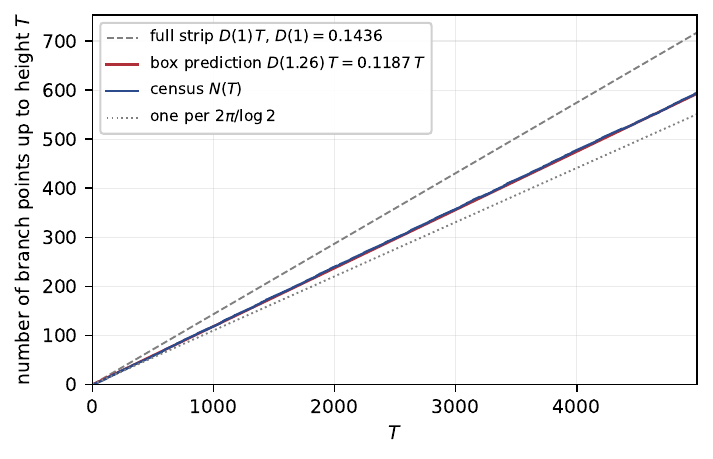}
\caption{Left: the $595$ tree zeros (solutions of $P(s) = \tfrac14$) in the
interior-certified box $[1.26, 2.72] \times [0.3, 5000]$, all left of $\sigma^{*}$
(Proposition~\ref{prop:strip}), with the unscanned band $\operatorname{Re} s < 1.26$
shaded. Right: the counting function $N(T)$ against the box-restricted prediction
$D(1.26)\,T$ (red), the full-strip asymptote $D(1)\,T$ with $D(1) = 0.1436$
(Corollary~\ref{cor:totaldensity}, dashed), and the naive one-per-period line
(dotted); the gap between the two theoretical lines is the tail density
$D(1) - D(1.26) = 0.025$ in $1 < \operatorname{Re} s < 1.26$.}
\label{fig:zeros}
\end{figure}

The Monte Carlo dominance probabilities give a curve $D(\sigma)$ rising from
$D(\sigma^{*}) = 0$ to
\[
D(1.30) = 0.1162,\;\; D(1.26) = 0.1188,\;\; D(1.10) = 0.1314,\;\;
D(1.05) = 0.1372,\;\; D(1) = 0.1436
\]
(Appendix~\ref{app:verification}), the last value being the total density of
Corollary~\ref{cor:totaldensity}. Against this, a census to height $5000$ in the
interior-certified window $[1.26, 2.72] \times [0.3, 5000]$
(Figure~\ref{fig:zeros}) locates $595$ tree zeros, all with
$1.2615 \le \operatorname{Re} s \le 2.5679$, hence all left of $\sigma^{*}$ as
Proposition~\ref{prop:strip} requires. The counting function $N(T)$ tracks the
box-restricted theoretical line $D(1.26)\,T$ closely (Figure~\ref{fig:zeros}, right):
$5000 \cdot D(1.26) = 594.2$ predicted against $595$ observed ($0.14\%$ discrepancy;
similarly, restricting to $\operatorname{Re} s \ge 1.30$ yields $583$ observed
against $5000 \cdot D(1.30) = 581.2$ predicted). The gap below the full-strip
asymptote $D(1)\,T$ is accounted for by the zeros with $1 < \operatorname{Re} s < 1.26$
outside the census box, whose asymptotic density is
$D(1) - D(1.26) = 0.0248 \approx 0.025$ (about $124$ additional zeros to height
$5000$). The mean spacing within the box is $8.39$ against the lightest-mode period
$2\pi/\log 2 = 9.06$. By Proposition~\ref{prop:dense} the left edge is not a barrier:
real parts are dense down to $\operatorname{Re} s = 1$, where almost periodicity
fails and the continuation \eqref{eq:Pcont}, with its Riemann-zero branch points,
takes over. What happens on and past that line is Problem~\ref{prob:zeros}.

\subsection{Spectral statistics and quasicrystal Bragg diffraction}\label{sec:spacings}

\begin{figure}[t]
\centering
\includegraphics[width=0.62\textwidth]{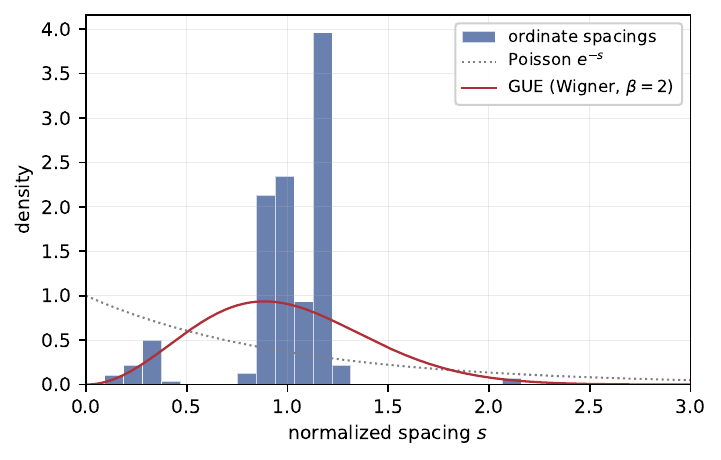}
\caption{Nearest-neighbour spacings of the $595$ tree-zero ordinates, normalized to
unit mean, against the Poisson law $e^{-s}$ and the GUE ($\beta = 2$) Wigner surmise
$\frac{32}{\pi^2}s^2 e^{-4s^2/\pi}$. At short range the distribution is markedly
narrower than either law ($8.1\%$ of gaps below $s = \tfrac12$, $\mathrm{CV} = 0.259$,
with a bimodal skeleton near $s = 1$), reflecting the almost periodic structure of
$P(s) - \tfrac14$ rather than random-matrix eigenvalue statistics.}
\label{fig:spacings}
\end{figure}

The $595$ ordinates are numerous enough to inspect their spacing statistics.
Normalizing to unit mean spacing, the nearest-neighbour distribution differs sharply
from both standard statistical-physics universality benchmarks: uncorrelated Poisson
levels (characteristic of integrable spectra) and the Gaussian Unitary Ensemble (GUE,
$\beta = 2$, characteristic of quantum-chaotic spectra and conjectured for the
Riemann zeros~\cite{montgomery}) (Figure~\ref{fig:spacings}). At short range the tree zeros are substantially
tighter than either reference law: the mass concentrates in a bimodal peak around
$s \approx 1$ (paced by the dominant $\log 2$ frequency perturbed by $\log 3$), the
coefficient of variation of the raw gaps is $0.259$ (against $0.422$ for GUE and $1$
for Poisson), and only $8.1\%$ of gaps fall below $s = \tfrac12$ (against $11.2\%$
for GUE and $39.3\%$ for Poisson). The smallest normalized gap observed is $0.095$,
a single close pair of ordinates near $t = 3724$ whose branch points sit at
well-separated real parts ($1.513$ and $1.358$): the ordinate gap is a
one-dimensional projection of a two-dimensional configuration, so occasional
near-coincidences in $t$ between points separated in $\sigma$ are expected and are
not near-collisions in the strip.

Long-range fluctuations tell a more nuanced story. Comparing the empirical number
variance $\Sigma^2(L)$ (estimated on overlapping windows of length $L$ with step
$L/4$) against both Poisson ($\Sigma^2(L) = L$) and exact GUE asymptotics
($\Sigma^2_{\mathrm{GUE}}(L)$ computed via the sine-kernel two-point cluster
function), we find
\[
\begin{array}{c|ccccc}
L & 1 & 2 & 5 & 10 & 20 \\ \hline
\Sigma^2_{\text{tree}}(L) & 0.20 & 0.27 & 0.57 & 0.70 & 1.06 \\
\Sigma^2_{\mathrm{GUE}}(L) & 0.34 & 0.42 & 0.51 & 0.58 & 0.65 \\
\Sigma^2_{\text{Poisson}}(L) & 1.00 & 2.00 & 5.00 & 10.00 & 20.00
\end{array}
\]
At small window sizes ($L = 1, 2$), the quasi-periodic skeleton is more rigid than
GUE; for $L \ge 5$, however, the empirical variance crosses above GUE (reaching
$1.06$ at $L = 20$, still nearly twenty times smaller than Poisson). Two cautions
govern this crossover: $595$ points is a modest sample for variance statistics, and
more importantly the census box truncates the strip at $\operatorname{Re} s = 1.26$,
so branch points meandering in and out of the left edge introduce slow count
fluctuations over multi-period windows. This matches the expected fingerprint of an
almost periodic analytic function observed in a finite vertical strip: a
quasi-periodic lattice (paced by $2\pi/\log 2$) dressed with defects from subleading
prime resonances and boundary crossings. Making this picture into a theorem is
Problem~\ref{prob:zeros}(c).

\begin{figure}[t]
\centering
\includegraphics[width=0.78\textwidth]{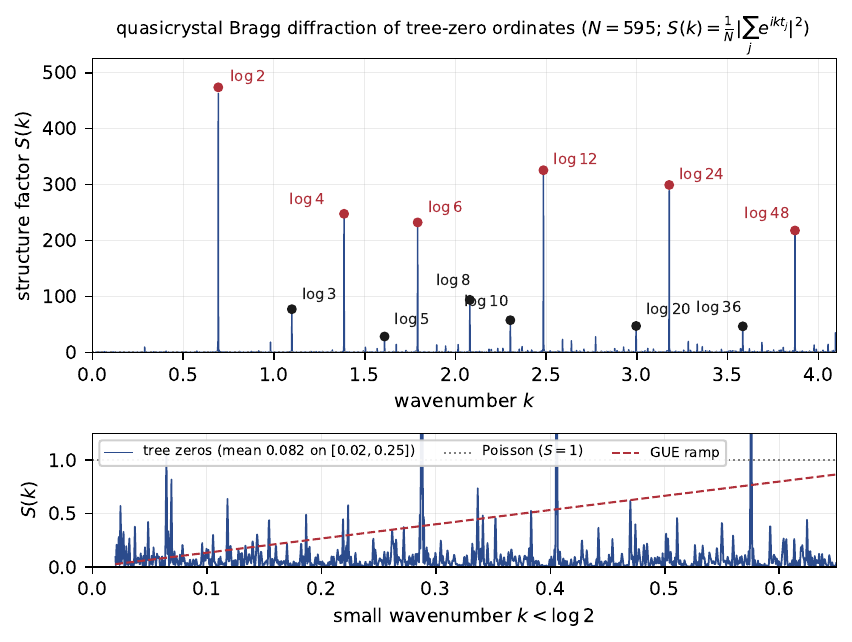}
\caption{One-dimensional static structure factor
$S(k) = \frac{1}{N}\bigl|\sum_j e^{ikt_j}\bigr|^2$ of the $595$ tree-zero ordinates.
Top: sharp $O(N)$ Bragg peaks at smooth integer wavenumbers $k = \log n$, dominated
by composite anharmonic combination lines ($\log 12$, $\log 24$, $\log 6$, $\log 48$)
in contrast with Riemann's prime-power-only diffraction. Bottom: small-wavenumber
zoom ($k < \log 2$) showing strong hyperuniform suppression below both the Poisson
baseline ($S = 1$) and the GUE linear ramp, punctured only by rational-ratio
difference lines such as $\log(4/3)$ and $\log(3/2)$.}
\label{fig:diffraction}
\end{figure}

To test the quasi-periodic structure directly with the standard probe of condensed-matter
physics, we compute the one-dimensional \emph{static structure factor} of the $N = 595$
ordinates,
\[
S(k) \;=\; \frac{1}{N}\,\Bigl|\sum_{j=1}^{N} e^{i k t_j}\Bigr|^{2}
\]
(Figure~\ref{fig:diffraction}). Uncorrelated Poisson levels give $S(k) \equiv 1$,
while GUE eigenvalues exhibit a linear ramp $S_{\mathrm{GUE}}(k) = \min(|k|/(2\pi\bar\rho), 1)$.
The tree-zero ordinates exhibit neither: they produce a sharp \emph{quasicrystal Bragg
diffraction pattern} over a strongly suppressed small-$k$ floor (mean $S(k) = 0.082$
on $k \in [0.02, 0.25]$, median $0.073$ over $[0.02, 4]$, evidencing pronounced
hyperuniform suppression of long-wavelength density fluctuations). Remarkably, the
dominant Bragg peaks sit at the logarithms of smooth \emph{composite} integers:
\[
\begin{array}{c|ccccccccc}
n & 2 & 12 & 24 & 4 & 6 & 48 & 8 & 3 & 10 \\ \hline
S(\log n) & 473.9 & 325.7 & 299.3 & 247.7 & 232.3 & 217.9 & 93.9 & 77.2 & 57.5
\end{array}
\]
together with $S(\log 20) = 47.1$, $S(\log 36) = 46.5$, and $S(\log 5) = 28.4$, while
difference-frequency sidebands appear below $\log 2$ at $\log(4/3) = 0.2877$ and
$\log(3/2) = 0.4055$. Splitting the census in half ($T < 2500$, $N = 298$, versus
$T < 5000$, $N = 595$, ratio $1.997$) doubles every peak height cleanly
($S_{\text{full}}/S_{\text{half}} = 1.991, 1.994, 1.966, 1.986, 2.027$ at
$n = 2, 12, 24, 4, 6$), confirming true $O(N)$ Bragg delta peaks in the thermodynamic
limit.

The contrast with Riemann's explicit formula is sharp and physically illuminating.
Because $\zeta(s)$ admits an Euler product, $\log\zeta(s) = \sum_{p,m} \frac{1}{m}p^{-ms}$
contains no cross-prime products, so the Fourier diffraction of the Riemann zeros
peaks \emph{only} at prime powers $k = \log(p^m)$, leaving composites such as
$\log 6$, $\log 12$, and $\log 24$ silent. By contrast, $P(s) = \tfrac14$ has no
Euler product: its nonlinear phase-locking mixes fundamental prime frequencies
$\log 2$ and $\log 3$ into anharmonic combination sidebands
$a\log 2 + b\log 3 = \log(2^a 3^b)$, making the composite peaks $\log 12$ and
$\log 24$ more than four times brighter than the fundamental $\log 3$ itself.

\subsection{Crossing \texorpdfstring{$\operatorname{Re} s = 1$}{Re s = 1}: branch points inside the critical strip}
\label{sec:critstrip}

Proposition~\ref{prop:dense} proves that solutions of $P(s) = \tfrac14$ accumulate
at every point of $\operatorname{Re} s = 1$ from the right. To see whether the branch
points actually \emph{cross} the convergence boundary into the critical strip
$\tfrac12 < \operatorname{Re} s < 1$, we evaluate the M\"obius continuation
\eqref{eq:Pcont} along horizontal paths from $\operatorname{Re} s = 3$ at fixed
$\operatorname{Im} s > 0$, tracking $\log\zeta(ks)$ continuously. Because all
nontrivial zeros of $\zeta$ up to height $100$ lie unconditionally on
$\operatorname{Re} s = \tfrac12$, while $\operatorname{Re}(ks) > 1$ for all $k \ge 2$
and $\operatorname{Re} s > \tfrac12$, the continued function $P(s)$ is strictly
single-valued and holomorphic on the entire open rectangle
$(\tfrac12, \infty) \times (0, 100)$.

\begin{figure}[t]
\centering
\includegraphics[width=0.76\textwidth]{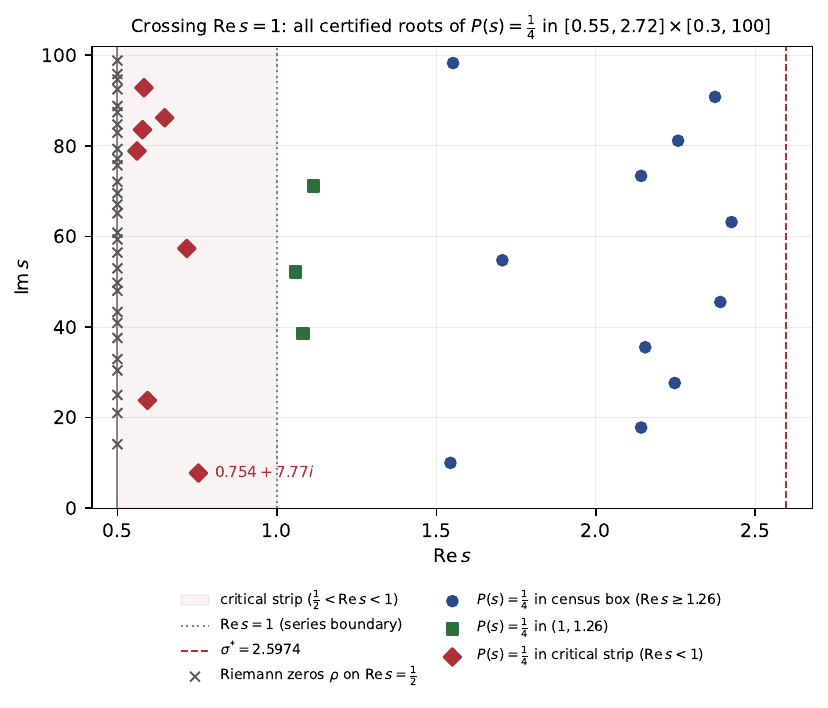}
\caption{Crossing the convergence boundary $\operatorname{Re} s = 1$: all certified
roots of $P(s) = \tfrac14$ in $[0.55, 2.72] \times [0.3, 100]$ plotted alongside the
first $29$ Riemann zeros $\rho$ on $\operatorname{Re} s = \tfrac12$ (grey crosses).
Blue circles: census box ($\operatorname{Re} s \ge 1.26$); green squares: band
$(1, 1.26)$; red diamonds: seven newly located branch points strictly inside the
critical strip $\tfrac12 < \operatorname{Re} s < 1$, beginning with
$0.754 + 7.77i$.}
\label{fig:critstrip}
\end{figure}

Direct argument-principle contour integration around $[0.55, 1.26] \times [0.3, 100]$
(split into four height bands $[0.3, 25]$, $[25, 50]$, $[50, 75]$, $[75, 100]$)
returns exact integer winding numbers $2.0000$, $1.0000$, $3.0000$, and $4.0000$,
certifying precisely $10$ solutions in that strip. Newton polishing locates all ten
to residuals below $10^{-15}$ (Table~\ref{tab:critstrip},
Figure~\ref{fig:critstrip}): three lie in $(1, 1.26)$ (including
$1.08195 + 38.63075\,i$, which the earlier coarse sweep had missed), and
\emph{seven lie strictly inside the critical strip} $\tfrac12 < \operatorname{Re} s < 1$.
In particular, $s = 0.75387614326 + 7.76668205587\,i$ is the lowest-height non-real
branch point of $Z_\cT$ in $\operatorname{Re} s > \tfrac12$, sitting below the first
entry of Table~\ref{tab:zeros} and below the first Riemann zero ($\gamma_1 = 14.1347$).
Thus the line $\operatorname{Re} s = 1$ is not a wall for the level set
$P(s) = \tfrac14$: the branch points cross smoothly into the critical strip and
cluster toward $\operatorname{Re} s = \tfrac12$ alongside the logarithmic branch
points planted by the Riemann zeros.

\begin{table}[ht]
\centering\footnotesize
\setlength{\tabcolsep}{4pt}
\begin{tabular}{@{}rlll@{\hspace{5mm}}rlll@{}}
\toprule
\# & $\operatorname{Re} s$ & $\operatorname{Im} s$ & region &
\# & $\operatorname{Re} s$ & $\operatorname{Im} s$ & region \\
\midrule
1 & $0.75387614326$ & $7.76668205587$ & critical strip &
6 & $1.11427926414$ & $71.13591189557$ & $(1, 1.26)$ \\
2 & $0.59423528699$ & $23.81557583588$ & critical strip &
7 & $0.56141369805$ & $78.86593884198$ & critical strip \\
3 & $1.08194686690$ & $38.63074864527$ & $(1, 1.26)$ &
8 & $0.57857284552$ & $83.55938204412$ & critical strip \\
4 & $1.05911500197$ & $52.18936157213$ & $(1, 1.26)$ &
9 & $0.64815910884$ & $86.20871753757$ & critical strip \\
5 & $0.71760168208$ & $57.35444895358$ & critical strip &
10 & $0.58320188355$ & $92.83786551407$ & critical strip \\
\bottomrule
\end{tabular}
\caption{All $10$ argument-principle-certified solutions of $P(s) = \tfrac14$ in
$[0.55, 1.26] \times [0.3, 100]$ (stored in \texttt{data/critical\_strip\_t100.txt},
each verified by horizontal M\"obius continuation to residual $< 10^{-15}$). Seven
lie strictly inside the critical strip $\tfrac12 < \operatorname{Re} s < 1$.}
\label{tab:critstrip}
\end{table}

\section{The additive bridge: states, processes, and classical observables}
\label{sec:bridge}

The additive world of the theory is flat: $\cA = \{\,n\,\ell : n \in \NN_{\ge1}\}$,
heaps of a unit quantum $\ell$ (``one liter''), with
$+\colon \cA \times \cA \to \cA$ ordinary accumulation. The question left open so far
is how $\cT$ and $\cA$ interact. The answer proposed here is that they do not
interact through a map $\cT \to \cA$: multiplication acts on quantities. Trees are
processes, and the output of the action is a third kind of object, a state of
clustered matter.

\subsection{States: grouped quantities}

\begin{definition}[Grouped quantities]\label{def:grouped}
Define \emph{packages} $t$ and \emph{quantities} $f$ by the mutual grammar
\[
t \;::=\; \ell \;\mid\; \pkg{f}\,,
\qquad\qquad
f \;::=\; t_1 \oplus t_2 \oplus \cdots \oplus t_m \quad (m \ge 1),
\]
where $\pkg{f}$ is a box containing the quantity $f$, and $\oplus$ is concatenation of
finite sequences of packages. Let $\cG$ denote the set of quantities. For $k \ge 2$
define the \emph{uniform grouping}
\[
k \odot f \;=\; \underbrace{\pkg{f} \oplus \pkg{f} \oplus \cdots \oplus \pkg{f}}_{k}.
\]
The \emph{flattening} $\alpha \colon \cG \to \cA$ counts atoms:
$\alpha(\ell) = \ell$, $\alpha(\pkg f) = \alpha(f)$,
$\alpha(f \oplus g) = \alpha(f) + \alpha(g)$. We identify $\cA$ with
$(\NN_{\ge1}, +)$ and write $\alpha(f) \in \NN_{\ge 1}$.
\end{definition}

\physread A quantity is matter with a cluster hierarchy: quanta in bottles,
bottles in cartons; nucleons in nuclei, nuclei in atoms. $\oplus$ places systems side
by side; $\alpha$ is the extensive observable, total particle number, blind to
packaging. $\cG$ refines $\cA$: a state remembers how it is packed. ($\oplus$ is
associative by construction, being concatenation; one may further quotient $\cG$ by
reordering of packages, and nothing below changes, as the proofs never use the order.)

\begin{definition}[The action]\label{def:action}
Define $\act \colon \cT \to \mathrm{Maps}(\cG, \cG)$ by
\[
\act(L_p)(f) = p \odot f,
\qquad
\act(T_1 \boxtimes T_2) = \act(T_1) \circ \act(T_2).
\]
\end{definition}

\begin{figure}[t]
\centering
\begin{tikzpicture}[
  bottle/.style={draw=plblue!55, fill=plblue!8, minimum width=3.6mm,
                 minimum height=6mm, inner sep=0pt},
  carton/.style={draw=plred!60, rounded corners=1pt, inner sep=2.2pt},
  lbl/.style={font=\footnotesize},
]
\begin{scope}
  \node[carton] (c1) {\begin{tikzpicture}\node[bottle]{};\node[bottle,right=1pt]{};\node[bottle,right=1pt,xshift=3.6mm]{};\end{tikzpicture}};
  \node[carton, right=3mm of c1] (c2) {\begin{tikzpicture}\node[bottle]{};\node[bottle,right=1pt]{};\node[bottle,right=1pt,xshift=3.6mm]{};\end{tikzpicture}};
  \node[lbl, above=1pt of c1.north west, anchor=south west, xshift=-2pt]
    {$\act(L_2\boxtimes L_3)(\ell)$: two cartons of three};
\end{scope}
\begin{scope}[xshift=6.6cm]
  \foreach \i in {0,1,2}{
    \node[carton] (d\i) at (\i*1.15,0)
      {\begin{tikzpicture}\node[bottle]{};\node[bottle,right=1pt]{};\end{tikzpicture}};
  }
  \node[lbl, above=1pt of d0.north west, anchor=south west, xshift=-2pt]
    {$\act(L_3\boxtimes L_2)(\ell)$: three cartons of two};
\end{scope}
\node[lbl] (six) at (5.6,-1.35) {$6\,\ell$};
\draw[-{Latex[length=1.6mm]}, gray!60] (1.2,-0.5) to[bend right=12] node[below,lbl,black]{$\alpha$} (six.west);
\draw[-{Latex[length=1.6mm]}, gray!60] (9.0,-0.5) to[bend left=12] node[below,lbl,black]{$\alpha$} (six.east);
\end{tikzpicture}
\caption{A tree acts on quantities as a process rather than a number.
$L_2\boxtimes L_3$ and $L_3\boxtimes L_2$ package one unit differently: two groups
of three versus three groups of two. As states they differ (whereas reassociation is
invisible to the action, Theorem~\ref{thm:assoc}); only the extensive count $\alpha$
collapses both to $6\ell$. Thus multiplication outputs clustered states rather than
flat sums, and commutativity and distributivity hold in expectation but not on
states (Theorems~\ref{thm:shadowaction}--\ref{thm:distrib}).}
\label{fig:bridge}
\end{figure}
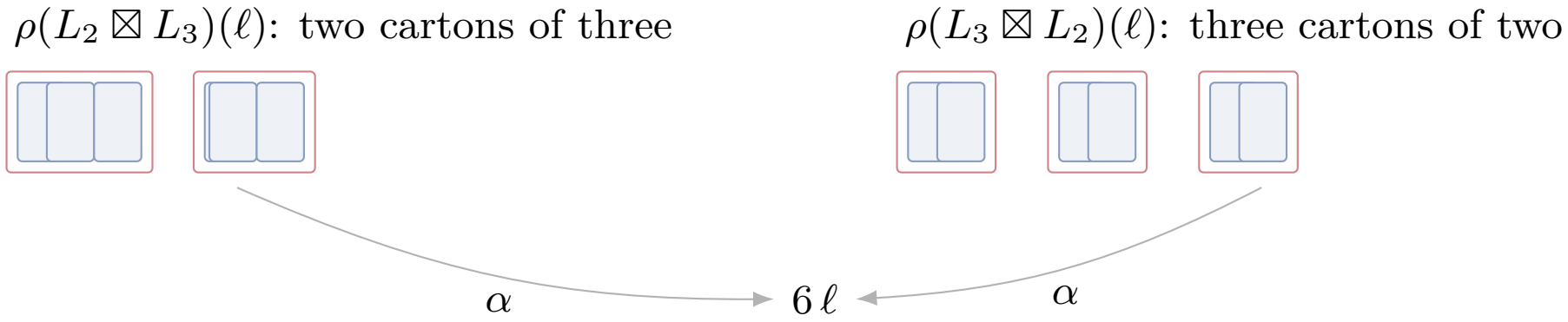

\begin{example}\label{ex:liters}
$\act(L_3)(\ell) = \pkg{\ell}\,\pkg{\ell}\,\pkg{\ell}$: three bottles of one liter.
Then
\[
\act(L_2 \boxtimes L_3)(\ell)
= 2 \odot \bigl(\pkg{\ell}\,\pkg{\ell}\,\pkg{\ell}\bigr)
= \pkg{\,\pkg{\ell}\,\pkg{\ell}\,\pkg{\ell}\,}\;\pkg{\,\pkg{\ell}\,\pkg{\ell}\,\pkg{\ell}\,}\,,
\]
two cartons each holding three bottles; whereas $\act(L_3 \boxtimes L_2)(\ell)$ is
three cartons each holding two bottles (Figure~\ref{fig:bridge}). Neither is ``six
liters''; both flatten to $6\ell$. The slogan of \S1 is now a statement about the
image of $\act$: multiplication outputs clustered states, never flat ones.
\end{example}

\subsection{The stratification theorems}

The three classical laws now separate into three different layers of observability.

\begin{theorem}[Associativity is additively invisible, exactly]\label{thm:assoc}
The action $\act$ factors through the associativity quotient $\cT \to \cW$, and the
induced map $\cW \to \mathrm{Maps}(\cG,\cG)$ is injective. Consequently the congruence
$\{(T, T') : \act(T) = \act(T')\}$ is precisely $\approx_a$.
\end{theorem}

\begin{proof}
\emph{Factoring:} $\mathrm{Maps}(\cG,\cG)$ is a monoid under composition, composition
is associative, and $\act$ sends $\boxtimes$ to $\circ$; hence
$\act((T_1 \boxtimes T_2)\boxtimes T_3) = \act(T_1)\circ\act(T_2)\circ\act(T_3)
= \act(T_1 \boxtimes(T_2 \boxtimes T_3))$, and $\act(T)$ depends only on
$\mathrm{word}(T)$.

\emph{Injectivity:} let $w = p_1 p_2 \cdots p_k$ and evaluate on the single quantum:
$F = \act(w)(\ell) = p_1 \odot \act(p_2\cdots p_k)(\ell)$ consists of exactly $p_1$
identical top-level packages whose common content is $\act(p_2 \cdots p_k)(\ell)$.
So from $F$ one reads off $p_1$ (the number of top-level packages) and recurses on the
content; the recursion terminates at the boxless quantum $\ell$. Distinct words
therefore give distinct maps.
\end{proof}

\physread Why does associativity feel inevitable, when nothing in \S\ref{sec:trees}
imposes it? Because processes compose: any semantics that interprets
multiplication as something one does (anything of the form
$\boxtimes \mapsto \circ$ into an endomorphism monoid) must identify at least
$\approx_a$, since composition of maps is associative whether we like it or not. Our
semantics identifies exactly $\approx_a$: nothing more is lost. Interaction
history is unobservable in any operational reading of multiplication; to observe it,
one would have to make states out of the processes themselves (currying), which is
precisely to leave the additive world. By contrast, nothing forces the process monoid
to be commutative, and indeed it is not.

\begin{theorem}[Commutativity survives until expectation]\label{thm:shadowaction}
For all $T \in \cT$ and $f \in \cG$:
\[
\alpha\bigl(\act(T)(f)\bigr) \;=\; N(T)\cdot \alpha(f).
\]
Hence the induced action on flat quantities $\cA$ is multiplication by the shadow, and
two trees act identically on $\cA$ iff $N(T) = N(T')$, i.e.\ (by
Proposition~\ref{prop:fta}) iff $T \,(\approx_a \vee \approx_c)\, T'$. In particular
$\act(L_2 \boxtimes L_3) \ne \act(L_3 \boxtimes L_2)$ as maps of $\cG$, yet both have
the same expectation: every observer reading only particle number sees
multiplication by $6$.
\end{theorem}

\begin{proof}
Induction: $\alpha(p \odot f) = p\,\alpha(f)$ since boxes are $\alpha$-transparent,
and $\alpha(\act(T_1\boxtimes T_2)(f)) = N(T_1)\,\alpha(\act(T_2)(f)) =
N(T_1)N(T_2)\,\alpha(f)$. The characterization of equal flat actions is unique
factorization. Distinctness on $\cG$ is Theorem~\ref{thm:assoc} (different words).
\end{proof}

The two observation layers thus recover the two axes of the coarse-graining square:
clustered observation quotients by exactly associativity, and extensive observation
quotients by exactly associativity and commutativity; the second ``exactly'' is
again the Fundamental Theorem of Arithmetic.

\begin{theorem}[Distributivity holds only in expectation]\label{thm:distrib}
For every $T \in \cT$ and $f, g \in \cG$:
\[
\act(T)(f \oplus g) \;\neq\; \act(T)(f) \oplus \act(T)(g)
\quad\text{in } \cG,
\qquad\text{yet}\qquad
\alpha\bigl(\act(T)(f \oplus g)\bigr) \;=\;
\alpha\bigl(\act(T)(f) \oplus \act(T)(g)\bigr).
\]
\end{theorem}

\begin{proof}
Let $p_1$ be the first letter of $\mathrm{word}(T)$. The left state consists of $p_1$
top-level packages; the right state consists of $2p_1$; since $p_1 \ge 2$ these
differ. Flattening both sides gives $N(T)(\alpha f + \alpha g)$ by
Theorem~\ref{thm:shadowaction}.
\end{proof}

``Process the merged system'' and ``process the parts, then merge'' are genuinely
different protocols with the same extensive outcome: the informal claim of \S1,
now a theorem. Note also the built-in one-sidedness: there is no
$(f \oplus g) \cdot T$ at all, because states are not processes. In Loday's
arithmetree~\cite{loday}, where both arguments are trees, distributivity likewise
survives on one side only.

\begin{center}
\begin{tabular}{@{}lccc@{}}
\toprule
law & in $\cT$ (microstates) & on states $\cG$ & in expectation ($\alpha$) \\
\midrule
associativity & fails (free) & \textbf{holds} & holds \\
commutativity & fails (free) & fails & \textbf{holds} \\
distributivity & not formulable & fails & \textbf{holds} \\
\bottomrule
\end{tabular}
\end{center}

\subsection{Where the primes come from}\label{sec:primesfrom}

The theory so far imports its particle spectrum from classical arithmetic. The bridge
removes this dependency: the primes can be found inside $\cG$.

\begin{definition}\label{def:groupable}
Call $n \in \NN_{\ge 2}$ \emph{groupable} if some quantity consisting of $k \ge 2$
identical packages, each containing $m \ge 2$ quanta, flattens to $n$, that is, if
$n = km$ with $k, m \ge 2$. Call $n$ \emph{prime} if it is not groupable.
\end{definition}

\physread A size is composite iff a heap of that size can crystallize into $k$
identical unit cells; the primes are the non-crystallizable sizes, the stable
particles of the decay chains of Remark~\ref{rem:bootstrap}. This is, of course, the
classical definition of primality. The content is that it is expressible entirely
inside the clustered additive world, using only $\odot$ and $\alpha$, with no imported
number labels. One can therefore \emph{define} the particle spectrum as the set of
non-groupable heap sizes and generate $\cT$ freely on it; the numerical label of a
prime leaf is recovered as the observable $\alpha$ of its heap. The foundational question
``are prime leaves labeled by known primes, or can the labels be derived?'' is thus
answered: the labels can be derived. What cannot be derived from the free multiplicative structure alone
(\S\ref{sec:priorart}) becomes derivable the moment the additive world and the action
are in place, because primality is an observational property of clustering.

\begin{remark}[Arithmetic functions on trees]\label{rem:functions}
Classical arithmetic functions pull back along $N$: the Euler totient gives
$\varphi_\cT(T) = N(T)\prod_{p\in\supp(T)}(1 - 1/p) = \varphi(N(T))$, factoring
through the double quotient, so it cannot separate $L_2\boxtimes L_3$ from
$L_3\boxtimes L_2$. A genuinely history-sensitive $\varphi^{\mathrm{tree}}$ would need
a recursion in $\boxtimes$ that descends to $\varphi\circ N$ yet distinguishes some
equal-shadow pair; likewise a shape-weighted zeta
$Z_\cT(s, q) = \sum_T q^{\,\mathrm{stat}(T)} N(T)^{-s}$ that escapes $P$. Both are open
(Problem~\ref{prob:totient}).
\end{remark}

\subsection{Two-dimensional rectangular assemblies: slicing trees with involutive transpose}
\label{sec:slicing}

The grouped-quantity action of \S\ref{sec:bridge} realizes non-commutativity through
nested packaging, but it collapses associativity (Theorem~\ref{thm:assoc}). A
complementary geometric realization of unevaluated arithmetic---one that couples
multiplicative shape with additive joins while retaining grouping history---is
provided by rectangular arrays equipped with edge-matched concatenation and an
involutive axis swap. This connects directly to two-dimensional picture
languages~\cite{giammarresi} and VLSI slicing trees~\cite{otten}.

Represent a rectangular block of area $n = rc$ by its shape-annotated symbol
$(r, c)_n$, reading $(\text{rows}, \text{columns})$. Introduce two operations:
\begin{enumerate}
\item a partial \emph{horizontal join} $+$, defined whenever two assemblies share the
same row count:
\[
(r, c_1)_{n_1} + (r, c_2)_{n_2} \;=\; (r,\, c_1 + c_2)_{n_1 + n_2};
\]
\item an \emph{axis transposition} $T$ swapping rows and columns,
$(r, c)_n^{T} = (c, r)_n$, subject to the involution law
\begin{equation}\label{eq:involution}
(A^{T})^{T} \;=\; A
\end{equation}
for every box or composite assembly $A$.
\end{enumerate}
Vertical stacking requires no second join symbol: two assemblies of equal column
count $c$ align after transposing both, joining horizontally, and transposing the
result back:
\[
A +_{\downarrow} B \;:=\; \bigl(A^{T} + B^{T}\bigr)^{T}.
\]
Thus $(r_1, c)_{n_1}$ stacked above $(r_2, c)_{n_2}$ evaluates to
$\bigl((c, r_1)_{n_1} + (c, r_2)_{n_2}\bigr)^{T} = (r_1 + r_2,\, c)_{n_1 + n_2}$.

\begin{example}[Four-piece slicing assembly of $30$]\label{ex:slicing30}
Take four unequal blocks: $(2,3)_6$, $(3,4)_{12}$, $(2,1)_2$, and $(2,5)_{10}$.
Transposing $(2,3)_6$ aligns its height with $(3,4)_{12}$ to build a top strip of
area $18$:
\[
(2,3)_6^{T} + (3,4)_{12} \;=\; (3,2)_6 + (3,4)_{12} \;=\; (3,\, 2+4)_{18}.
\]
The bottom pair already shares height $2$, forming a strip of area $12$:
\[
(2,1)_2 + (2,5)_{10} \;=\; (2,\, 1+5)_{12}.
\]
Both strips have total width $6$, even though their internal vertical seams fall at
different columns ($2+4$ above versus $1+5$ below). Stacking them using only $+$ and
$T$ gives
\[
\Bigl(\bigl((2,3)_6^{T} + (3,4)_{12}\bigr)^{T}
      + \bigl((2,1)_2 + (2,5)_{10}\bigr)^{T}\Bigr)^{T}
\;=\; (3+2,\, 6)_{30} \;=\; (5,6)_{30}.
\]
The successive evaluations exhibit a nested coarse-graining of history analogous to
Figure~\ref{fig:square}: the final symbol $(5,6)_{30}$ retains only the outer
dimensions, $(3+2, 6)_{30}$ remembers the outer horizontal seam, and the full
expression records the complete slicing tree (internal seams, grouping order, and
transposition). Notice also that even along a single axis, grouping history remains
visible: for three blocks of height $3$ and widths $1, 2, 3$, the expressions
$(A + B) + C$ and $A + (B + C)$ yield identical $3 \times 6$ tilings with the same
cells and seams, yet pass through distinct intermediate blocks of area $9$ versus
$15$.
\end{example}

\begin{proposition}[Role of the involution for finite history counts]\label{prop:involution}
Fix a family of primitive rectangular tiles containing only finitely many tiles of
any given area $n \ge 1$ (for example, $1 \times p$ prime bars, or all integer
rectangles $(r, c)_m$ with $rc = m \ge 1$).
\begin{enumerate}
\item[(i)] Without \eqref{eq:involution}, every single tile $A$ admits infinitely
many distinct assembly histories $A, A^{TT}, A^{TTTT}, \dots$ of the same area and
shape.
\item[(ii)] Modulo the involution relation $(A^{T})^{T} = A$ (reducing every
expression by canceling adjacent outer transpositions on any subassembly), the set of
reduced slicing-tree histories evaluating to any fixed area $n \ge 1$ is finite,
while non-associative parenthesizations $(A + B) + C$ and $A + (B + C)$ remain
distinct.
\end{enumerate}
\end{proposition}

\begin{proof}
(i) is immediate. For (ii), every reduced assembly of area $n$ is either a primitive
tile (optionally transposed once, at most $2$ orientations per tile of area $n$) or
has the form $E$ or $E^{T}$ where $E = E_1 + E_2$ joins two reduced subassemblies of
positive areas $n_1, n_2$ with $n_1 + n_2 = n$. Because every composition strictly
increases total area and each node carries at most one non-canceling outer $T$,
induction on $n$ shows that the number of reduced histories of area $n$ is finite.
Because \eqref{eq:involution} acts only on unary $T$-chains and imposes no
reassociation rule on $+$, distinct parenthesizations of a multi-block join never
collapse.
\end{proof}

In the vocabulary of this paper, the involution $(A^T)^T = A$ plays the exact role
needed to give rectangular slicing assemblies a well-defined finite degeneracy
$g_{\mathrm{slice}}(n)$ and configurational entropy $\log g_{\mathrm{slice}}(n)$ over
each area $n$, bridging the purely multiplicative microstates of \S\ref{sec:square}
and the additive--multiplicative expressions of \S\ref{sec:cost}. Because every
reduced expression modulo $(A^T)^T = A$ has a unique root type (primitive tile,
untransposed horizontal join $E_1 + E_2$, or transposed horizontal join
$(E_1 + E_2)^T$), exact dynamic programming over integer factorizations $rc = n$
computes $g_{\mathrm{slice}}(n)$ directly (\texttt{primeleaf.slicing}).

\begin{proposition}[Two-dimensional slicing primality criterion]\label{prop:slicingprime}
Let $g_{\mathrm{slice}}^{\mathrm{unit}}(n)$ denote the number of reduced slicing
trees of area $n$ built from the transpose-invariant unit square $(1,1)_1$ modulo
$(A^T)^T = A$. On $1 \times c$ strips this reproduces the Catalan numbers $C_{c-1}$,
and on $k \times k$ squares it gives the guillotine-dissection history counts
$1, 2, 64, 19450, \dots$ For every integer $n \ge 2$,
\[
g_{\mathrm{slice}}^{\mathrm{unit}}(n) \;\ge\; 2\,C_{n-1},
\]
with equality if and only if $n$ is prime.
\end{proposition}

\begin{proof}
Every $1 \times n$ strip can be built only by horizontal joins of shorter $1 \times c$
strips, giving $C_{n-1}$ histories, and transposing yields $C_{n-1}$ histories for
the $n \times 1$ strip (for $n \ge 2$ these shapes are distinct). Thus the two
one-dimensional strips contribute exactly $2C_{n-1}$. When $n$ is prime, no
factorization $n = rc$ with $r, c \ge 2$ exists, so no other shape occurs. When $n$
is composite, any nontrivial factorization $n = rc$ with $r, c \ge 2$ admits at least
one genuine two-dimensional slicing history (build $r$ horizontal $1 \times c$ strips
and stack them via $T$), yielding a strictly positive two-dimensional excess
$g_{\mathrm{slice}}^{\mathrm{unit}}(n) - 2C_{n-1} > 0$.
\end{proof}

Table~\ref{tab:slicing} lists the first values of $g_{\mathrm{slice}}^{\mathrm{unit}}(n)$
alongside the vacuum-free prime-bar variant $g_{\mathrm{slice}}^{\mathrm{prime}}(n)$
(whose primitive tiles are oriented prime bars $(1, p)$ and $(p, 1) = (1, p)^T$).
In the prime-bar model, the opening of two-dimensional interiors on composites is
strong enough to reverse monotonicity locally: $g_{\mathrm{slice}}^{\mathrm{prime}}(12)
= 1148 > 1114 = g_{\mathrm{slice}}^{\mathrm{prime}}(13)$. Unlike the multiplicative
tree gas (where entropy scales logarithmically with $n$, $\log g_\cT \sim \sigma^*\log n$),
additive slicing entropy grows extensively with area ($\log g_{\mathrm{slice}}^{\mathrm{unit}}(n)
\ge n\log 4 + O(\log n)$), reflecting the difference between additive energy $E = n$
and multiplicative energy $E = \log n$.

\begin{table}[ht]
\centering\small
\begin{tabular}{@{}rrrrrrrrrrrrr@{}}
\toprule
$n$ & 1 & 2 & 3 & 4 & 5 & 6 & 7 & 8 & 9 & 10 & 11 & 12 \\
\midrule
$g_{\mathrm{slice}}^{\mathrm{unit}}(n)$ & 1 & 2 & 4 & 12 & 28 & 100 & 264 & 948 & 2924 & 10360 & 33592 & 124400 \\
$g_{\mathrm{slice}}^{\mathrm{unit}}(n) - 2C_{n-1}$ & --- & 0 & 0 & 2 & 0 & 16 & 0 & 90 & 64 & 636 & 0 & 6828 \\
$g_{\mathrm{slice}}^{\mathrm{prime}}(n)$ & 0 & 2 & 2 & 4 & 6 & 16 & 18 & 56 & 80 & 236 & 246 & 1148 \\
\bottomrule
\end{tabular}
\caption{Exact involutive slicing-tree degeneracies modulo $(A^T)^T = A$
(\texttt{python -m primeleaf slicing}). The two-dimensional excess
$g_{\mathrm{slice}}^{\mathrm{unit}}(n) - 2C_{n-1}$ vanishes precisely on primes
(Proposition~\ref{prop:slicingprime}); at $n = 13$, $g_{\mathrm{slice}}^{\mathrm{prime}}(13)
= 1114 < 1148 = g_{\mathrm{slice}}^{\mathrm{prime}}(12)$.}
\label{tab:slicing}
\end{table}

\section{Computational content}\label{sec:comp}

If the primes are the particles of this gas, can the gas help us find them?
Counting cannot, for two reasons given below; the cost of expressions, on the other
hand, is where the theory meets the complexity of primes.

First, degeneracy determines
primality only circularly: rearranging the recursion of Proposition~\ref{prop:gT},
\[
[\,n \text{ prime}\,] \;=\; g_\cT(n) - \sum_{d \mid n,\, 1<d<n} g_\cT(d)\,g_\cT(n/d),
\]
but the right side consumes the divisor structure of $n$, which is what one is trying
to find. Second, every degeneracy is \emph{shape-blind}: $g_{\mathcal X}(n)$ depends
only on the exponent multiset $\{\alpha_p\}$, not on which primes carry them (the
closed formulas of Propositions~\ref{prop:gT}--\ref{prop:gW} involve only the
$\alpha_p$; for $\cB$, the divisor lattice is a product of chains of those lengths).
So $12 = 2^2\cdot 3$, $18 = 2\cdot 3^2$, and $20 = 2^2\cdot 5$ share every count
($g_\cT = 6$, $g_\cB = 2$, $g_\cW = 3$). Once $n$ is factored, $g_\cT(n)$ and
$g_\cW(n)$ are computable in $\mathrm{poly}(\log n)$ arithmetic operations from the
closed formulas of Propositions~\ref{prop:gT}--\ref{prop:gW}, whereas the
divisor-lattice recursion of Proposition~\ref{prop:gB} for $g_\cB(n)$ scales with
the divisor count $d(n) = \prod_p (\alpha_p + 1)$ (which can be superpolynomial in
$\log n$ on highly composite numbers). This is freeness seen computationally:
the tree layer is syntax over its input spectrum, so whatever
algorithmic leverage exists must come from outside the counting.

What the microstate view does compute is the shape of a typical integer. Draw
$n$ uniformly below $x$ and $T$ uniformly from its fiber $N^{-1}(n)$: by the
splitting of Proposition~\ref{prop:gT} the shape and leaf-word are independent, the
shape uniform Catalan, while Erd\H{o}s--Kac~\cite{erdoskac} makes the leaf count
$\Omega(n)$ Gaussian around $\log\log x$. So a random integer at full resolution is a
uniform random binary tree with $\approx \log\log x$ leaves (five or six for
$x = 10^{100}$), carrying no arithmetic information in its shape, of height
$\asymp \sqrt{\log\log x}$~\cite{flajoletodlyzko}. One can even sample a random
integer together with its factorization in polynomial time~\cite{bach,kalai}: the gas
is efficiently samplable, though deterministically aiming at a prime is not
known to be (\S\ref{sec:costlandscape}).

\subsection{Expression cost: the invariant that escapes \texorpdfstring{$P$}{P}}\label{sec:cost}

Everything so far in this paper is a functional of the input spectrum: the partition
functions of \S\ref{sec:zeta} through $P(s), P(2s), \dots$ (\S\ref{sec:analytic}),
the degeneracies through the exponent profile (shape-blindness above). Here is the
first invariant that is not.
Extend the grammar of \S\ref{sec:trees} with addition, as anticipated by the bridge:
define \emph{expressions}
\[
E \;::=\; 1 \;\mid\; (E_1 \oplus E_2) \;\mid\; (E_1 \boxtimes E_2),
\]
with evaluator $\mathrm{ev}(1) = 1$,
$\mathrm{ev}(E_1 \oplus E_2) = \mathrm{ev}(E_1) + \mathrm{ev}(E_2)$,
$\mathrm{ev}(E_1 \boxtimes E_2) = \mathrm{ev}(E_1)\,\mathrm{ev}(E_2)$, and cost the
number of $1$-leaves. The minimum cost
\[
\|n\| \;=\; \min\{\,\mathrm{cost}(E) : \mathrm{ev}(E) = n\,\}
\]
is the classical \emph{integer complexity} of Mahler--Popken~\cite{mahlerpopken}
(OEIS A005245~\cite{oeis}), with $3\log_3 n \le \|n\| \le 3\log_2 n$ for $n > 1$;
allowing subexpression reuse (straight-line programs) gives the Shub--Smale measure
$\tau(n) = O(\log n)$~\cite{shubsmale}.

Cost sees what no degeneracy can: $\|4\| = 4$ while $\|9\| = 6$, although $4 = 2^2$
and $9 = 3^2$ have the same exponent profile. Structurally it is a bridge quantity:
it measures how expensively an integer can be synthesized once additions are allowed
inside the build, and it is where the known connections between the structure of
multiplication and the complexity of primes live:

\begin{proposition}[Wilson's theorem as an expression statement]\label{prop:wilson}
\begin{enumerate}
\item[(i)] $n \ge 2$ is prime if and only if $(n-1)! \equiv -1 \pmod n$.
\item[(ii)] If $(x, N) \mapsto x! \bmod N$ were computable in time polynomial in
$\log N$, then factoring would be in polynomial time.
\end{enumerate}
\end{proposition}

\begin{proof}
(i) is Wilson's theorem. (ii): $\gcd(x! \bmod N,\, N) = \gcd(x!,\, N)$, which equals
$1$ exactly when $x$ is smaller than the least prime factor of $N$ and exceeds $1$
from that point on; binary search over $x \in [1, N]$ therefore finds the least prime
factor with $O(\log N)$ evaluations, and recursion factors $N$ completely.
\end{proof}

The same object carries the deeper conjectures. If $n!$ had straight-line programs of
size polylogarithmic in $n$, factoring would have polynomial-size circuits (folklore;
see Blum--Cucker--Shub--Smale~\cite{bcss}), and the Shub--Smale $\tau$-conjecture
(a polynomial bound on the integer roots of a polynomial in terms of its program
size) implies $\mathrm{P}_{\mathbb C} \neq \mathrm{NP}_{\mathbb C}$~\cite{shubsmale}.
In the vocabulary of this paper: the computational hardness of arithmetic lives at
the additive--multiplicative interface of \S\ref{sec:bridge}, in the cost of
synthesizing specific integers with additions, and Wilson's theorem puts primality
one factorial-expression away.

The theory also suggests its own cost observable. Define the \emph{factored cost} and
the \emph{addition dividend}
\[
A(n) \;=\; \sum_{p^a \parallel n} a\,\|p\|,
\qquad
\delta(n) \;=\; A(n) - \|n\| \;\ge\; 0:
\]
$A(n)$ is the cost of the cheapest expression that respects the prime factorization
(synthesize each prime additively, then multiply), and $\delta(n)$ is the saving that
additions \emph{above} the factorization can buy. The long-standing open question
whether $\|2^k\| = 2k$ is exactly the statement $\delta \equiv 0$ on powers of two;
and $\delta$ is not identically zero: $\delta(55) \ge 1$, since
$A(55) = \|5\| + \|11\| = 13$ while $55 = 2 \cdot 27 + 1$ gives $\|55\| \le 12$.
Moreover, because $A$ is completely additive ($A(mn) = A(m) + A(n)$) while $\|\cdot\|$
is subadditive ($\|mn\| \le \|m\| + \|n\|$), the addition dividend is superadditive,
$\delta(mn) \ge \delta(m) + \delta(n)$; in particular $\delta(55^{k}) \ge k$, so
$\delta$ is unbounded. Beyond this, little about the distribution of $\delta$ appears
to be known; see Problem~\ref{prob:cost}.

\subsection{What finding a prime costs}\label{sec:costlandscape}

Recognizing primes is solved:
PRIMES $\in$ P~\cite{aks}. Hitting one randomly is easy: by the prime number
theorem a random $n$-bit integer is prime with probability $\sim 1/(n \log 2)$, so
sampling plus testing generates an $n$-bit prime in expected time
$\widetilde{O}(n^3)$~\cite{crandallpomerance}. The genuine open problem, the
Polymath~4 problem~\cite{polymath}, is deterministic generation:

\begin{center}\small
\begin{tabular}{@{}lll@{}}
\toprule
task & best known & status \\
\midrule
test an $n$-bit integer & deterministic $\mathrm{poly}(n)$~\cite{aks} & solved \\
generate, randomized & $\widetilde O(n^3)$: sample and test & routine \\
generate, deterministic & $\sim 2^{n/2}$: analytic $\pi(x)$ methods~\cite{polymath} & open, even under RH \\
generate, pseudodeterministic & $\mathrm{poly}(n)$, infinitely many $n$~\cite{chenluors} & frontier \\
quantum search & $\sim 2^{0.2625\,n}$: Grover~\cite{grover} on~\cite{bhp} & quadratic-type gain \\
\bottomrule
\end{tabular}
\end{center}

Even the Riemann Hypothesis only bounds prime gaps by $O(\sqrt{x}\log x)$, leaving a
$2^{n/2}$ search; a Cram\'er-type gap bound $O(\log^2 x)$~\cite{cramer} would make
``scan forward and test'' polynomial. The two available attack surfaces, gap bounds
and derandomization, are the two places where this paper has located the remaining
hardness. Gap bounds are quantitative statements about the additive--multiplicative
interface: \S\ref{sec:bridge} names the interface but is not yet quantitative.
Derandomization is a problem of aiming: the primes are dense and efficiently
recognizable, and a deterministic generator is, in the end, a short expression that
evaluates to a prime, which places the problem in the expression-cost frame of
\S\ref{sec:cost}. In summary, the theory maps where the hardness cannot be
(shape-blind counting) and poses cost questions at the interface where it can be; it
does not provide a shortcut.

\section{Open problems}\label{sec:open}

\begin{question}[Tree-zero distribution: across $\operatorname{Re} s = 1$ and beyond]
\label{prob:zeros}
Proposition~\ref{prop:dense} proves that the real parts of tree zeros are dense in
$[1, \sigma^{*}]$, Theorem~\ref{thm:density} settles their asymptotic density in
substrips of $\operatorname{Re} s > 1$, Corollary~\ref{cor:totaldensity} evaluates
the total density $D(1) = 0.1436\dots$, and \S\ref{sec:critstrip} certifies seven
branch points strictly inside the critical strip $\tfrac12 < \operatorname{Re} s < 1$
up to height $100$. Remaining: (a) critical-strip asymptotics: determine the
asymptotic counting function of solutions to $P(s) = \tfrac14$ in
$\tfrac12 < \operatorname{Re} s \le 1$ (where almost periodicity fails and the
Riemann zeros on $\operatorname{Re} s = \tfrac12$ govern \eqref{eq:Pcont}), and
explore whether roots exist on other sheets or for $0 < \operatorname{Re} s < \tfrac12$;
(b) upgrade $D(1)$ to a boundary count: is the number of zeros with
$\operatorname{Re} s > 1$ and $0 < t \le T$ asymptotic to $D(1)\,T$, or does
accumulation near $\operatorname{Re} s = 1$ add a correction? (c) prove the
diffraction and correlation laws of \S\ref{sec:spacings}: compute analytically the
limiting Bragg amplitudes $\lim_{T\to\infty} N(T)^{-1}\sum e^{i t_j \log n}$ and the
full-strip number variance without box truncation; (d) a Lee--Yang-type question: is
there a natural deformation of the gas for which the branch points align on a line?
(e) the same program for the level sets $P(s) = c$, $0 < c < 1$, of which the tree
zeros are $c = \tfrac14$ and the Boltzmann-gas poles $c = 1$: the fugacity of
Remark~\ref{rem:fugacity} realizes the family $c = 1/(4z)$.
\end{question}

\begin{question}[The cascade of the non-planar gas]\label{prob:cascade}
The continuation
\[
Z_\cB(s) = 1 - \sqrt{1 - 2P(s) - Z_\cB(2s)}
\]
propagates each singularity of $Z_\cB$ at $s_0$ to potential singularities at
$s_0/2, s_0/4, \dots$ and mixes them with those of $P$. Map this self-similar
singularity structure; determine whether $Z_\cB$ has a natural boundary strictly to
the right of $\operatorname{Re} s = 0$.
\end{question}

\begin{question}[Beyond the single-particle input]\label{prob:twovar}
Every one-variable partition function of \S\ref{sec:zeta} is a functional of
$P(s), P(2s), \dots$ Find a natural two-variable $Z_\cT(s,q)$ (weighting a shape
statistic of the history) that is provably \emph{not} such a functional, and study its
phase diagram in $(s,q)$.
\end{question}

\begin{question}[History-sensitive totient]\label{prob:totient}
Construct $\varphi^{\mathrm{tree}}$ as in Remark~\ref{rem:functions} (a $\boxtimes$-recursion
descending to $\varphi\circ N$ that separates some equal-shadow pair), ideally with an
inclusion--exclusion interpretation over subtrees.
\end{question}

\begin{question}[The full expression calculus and slicing degeneracies]\label{prob:calculus}
\S\ref{sec:bridge} lets processes act on states, \S\ref{sec:slicing} builds
two-dimensional slicing histories modulo $(A^{T})^{T} = A$, and \S\ref{sec:cost}
equips the two-sorted expression grammar with a cost. Two structural questions remain:
first, develop the \emph{rewriting theory} of the expression calculus---treating
distributivity as a directed rewrite rule (an evaluation step) rather than an
equation, studying normal forms and confluence, and relating them to Loday's grove
addition~\cite{loday,brunoyasaki}; second, determine the asymptotic growth and
generating function of the involutive slicing degeneracy $g_{\mathrm{slice}}(n)$ of
Proposition~\ref{prop:involution}.
\end{question}

\begin{question}[The addition dividend]\label{prob:cost}
Determine the behavior of $\delta(n) = A(n) - \|n\|$ (\S\ref{sec:cost}). We have seen
that $\delta$ is superadditive and unbounded ($\delta(55^{k}) \ge k$). Is
$\delta \equiv 0$ on powers of two (equivalently, $\|2^k\| = 2k$)? What is its average
order? Is $\|n\|$ computable in time polynomial in $\log n$? And the structured
refinement: quantify the \emph{cost of remembering}, the minimal cost of an expression
whose multiplicative skeleton is constrained to a fixed corner of the coarse-graining
square.
\end{question}

\begin{question}[Axiomatics of the bridge]\label{prob:axioms}
Characterize the pair $(\cG, \alpha)$ abstractly: for which ``clustering worlds'' does
Theorem~\ref{thm:assoc} hold with exactly $\approx_a$, and is $(\cG,\alpha)$
universal among them?
\end{question}

\section*{Acknowledgments}

During the preparation of this work the author used multiple AI systems for drafting,
computation, and verification. The author reviewed, edited, and verified all content
and takes full responsibility for it. All quantitative claims are independently
reproducible from the accompanying code (see the data availability statement).

\section*{Data and code availability}

All computations in this paper are reproducible from the open-source
\texttt{primeleaf} Python package (v0.3.0) and scripts at
\url{https://github.com/gbarbalinardo/primeleaf}, archived on Zenodo at
\url{https://doi.org/10.5281/zenodo.21252898}. The repository includes the
computed tree zeros to height $5000$, the certified critical-strip roots to height
$100$, the density curve, the figure-generation scripts, and a test suite; the
commands reproducing each part of Appendix~\ref{app:verification} are listed there.

\appendix
\section{Computational verification}\label{app:verification}

All computations are reproducible from the accompanying \texttt{primeleaf} Python
package (see the repository \texttt{README} for installation):
\texttt{python -m primeleaf verify-combinatorics} reproduces the combinatorial
checks below, \texttt{verify-zeta}, \texttt{constants}, and \texttt{thermodynamics}
the identities, critical exponents, Delange constants, and equilibrium response
curves, \texttt{verify-box} the argument-principle check, \texttt{slicing} the
two-dimensional involutive slicing counts, and \texttt{census}, \texttt{dominance},
\texttt{density}, \texttt{spacings}, and \texttt{diffraction} the branch-point
census, dominance probabilities, spacings, and quasicrystal structure factor.

\subsection{Combinatorial checks}

For every $n \le 20000$: the closed formula of Proposition~\ref{prop:gT} agrees with a
direct recursive enumeration $g_\cT(n) = [n \in \mathbb{P}] + \sum_{d \mid n,\, 1<d<n}
g_\cT(d)\, g_\cT(n/d)$; the multinomial of Proposition~\ref{prop:gW} agrees with the
first-letter recursion; and the unordered recursion of Proposition~\ref{prop:gB}
reproduces the Wedderburn--Etherington numbers
$1,1,1,2,3,6,11,23,46,98,207,451,983,2179$ at $n = 2^k$, $k \le 14$, as well as the
hand-enumerated values $g_\cB(12)=2$, $g_\cB(24)=4$, $g_\cB(30)=3$. The original
formula and program of OEIS entry A375120 used ordered pairs on the diagonal and
first diverged from the unordered count at $n = 144$ ($42$ against the true $41$);
following this comparison the entry was corrected in July 2026 and now lists the
unordered counts to $n = 10000$ (Remark~\ref{rem:newseq}).

\subsection{Analytic checks, constants, and Delange asymptotics}

With $g_\cT(n)$, $g_\cB(n)$ enumerated for $n \le 20000$, partial sums of the
Dirichlet series were compared with the closed/functional forms of
Theorem~\ref{thm:funceq}:

\begin{center}\small
\begin{tabular}{@{}llll@{}}
\toprule
series & $s$ & partial sum vs.\ closed form & difference \\
\midrule
$Z_\cT$ & $3$ & $0.225547637865\ldots$ vs.\ $0.225705704214\ldots$ & $-1.6\cdot10^{-4}$ (tail) \\
$Z_\cT$ & $4$ & $0.084059063652\ldots$ vs.\ $0.084059066410\ldots$ & $-2.8\cdot10^{-9}$ \\
$Z_\cT$ & $6$ & agreement & $-3.1\cdot10^{-18}$ \\
$Z_\cB$ & $3$ & agreement & $-4.0\cdot10^{-7}$ \\
$Z_\cB$ & $4$ & agreement & $-1.1\cdot10^{-11}$ \\
\bottomrule
\end{tabular}
\end{center}

\noindent
the residual differences being exactly the truncation tails expected from the critical
exponents. Constants (via \texttt{mpmath.primezeta} at 25--30 significant digits):
\[
\begin{aligned}
\sigma^{*} &= 2.59738512713467162\dots, &\quad P'(\sigma^{*}) &= -0.230054805474\dots,\\
\sigma_\cB &= 1.98847685180090810\dots, &\quad Z_\cB(\sigma_\cB) &= 1\ (\text{verified to } 10^{-6}),\\
\sigma_\cW &= 1.39943332872633032\dots, &\quad P'(\sigma_\cW) &= -1.73115620186\dots,\\
\rho_{\text{Kalm\'ar}} &= 1.72864723899818362\dots, &\quad P(2) &= 0.45224742004106550\dots
\end{aligned}
\]
For Theorem~\ref{thm:delange}, the Delange leading constants evaluate to
\[
c_\cW = 0.412773237094\dots, \qquad
c_\cT = 0.0520924007915\dots, \qquad
c_\cB = 0.151802282202\dots
\]
Comparing against brute-force sums up to $x = 200000$ gives the ratios
\begin{align*}
\frac{\sum_{n\le x} g_\cW(n)}{c_\cW x^{\sigma_\cW}} &= 1.0006, \\
\frac{\sum_{n\le x} g_\cT(n)\log n}{c_\cT x^{\sigma^{*}}(\log x)^{-1/2}} &= 1.0458
  \quad\text{(raw sum ratio $1.0822$)}, \\
\frac{\sum_{n\le x} g_\cB(n)\log n}{c_\cB x^{\sigma_\cB}(\log x)^{-1/2}} &= 1.0797
  \quad\text{(raw sum ratio $1.1299$)},
\end{align*}
consistent with the expected $O(1/\log x)$ subleading
corrections ($\log 200000 \approx 12.21$).

For the classical bootstrap of Remark~\ref{rem:bootstrap} on the prime spectrum:
Boltzmann counting, $P(\beta_H) = 2\log2 - 1$, gives
$\beta_H = 2.14875116590273\dots$; Bose counting, solving
$P(s) + 2\sum_{k\ge2} G(ks)/k = 2\log 2 - 1$ with $G$ computed by the
argument-doubling cascade, gives $\beta_H = 2.30723145510135\dots$ with
$G(\beta_H) = 0.6646652572\dots$

\subsection{Tree zeros}

The zeros of Table~\ref{tab:zeros} were located by a grid scan of
$|P_{\le 20000}(s) - \tfrac14|$ (truncated prime sum, step $0.02$) over
$[1.40, 2.70] \times [0.3, 50]$, followed by Newton polishing on the full
$\texttt{primezeta}$ at 20 significant digits; each reported zero satisfies
$|P(s) - \tfrac14| < 10^{-15}$. Direct contour integration of the argument principle
$\frac{1}{2\pi i}\oint \frac{P'(s)}{P(s)-\tfrac14}\,ds$ around the boundary of
$[1.26, 2.72] \times [0.3, 50]$ (\texttt{python -m primeleaf verify-box}) returns
$5.000000000000001$, certifying that the five entries of Table~\ref{tab:zeros}
exhaust all branch points in that rectangle. Extending the argument-principle
certification across $\operatorname{Re} s = 1$ using the continuous horizontal
M\"obius continuation (\texttt{primeleaf.zeros.prime\_zeta\_continued}) on
$[0.55, 1.26] \times [0.3, 100]$ returns exact integer winding counts
$2, 1, 3, 4$ across the four $25$-unit height bands ($10$ roots total, stored in
\texttt{data/critical\_strip\_t100.txt} and listed in Table~\ref{tab:critstrip}),
all polished to residuals below $10^{-15}$.

\subsection{Zero census, density curve, and spacings}

\emph{Census} (\S\ref{sec:density}, \S\ref{sec:spacings}, command
\texttt{python -m primeleaf census}). The scan covers the interior-certified box
$[1.26, 2.72] \times [0.3, 5000]$ with primes up to $2 \times 10^5$ (grid
$0.02 \times 0.05$, seed threshold $0.09$, Newton polish on the full
\texttt{primezeta} at 18 significant digits, residuals below $10^{-14}$): $595$
branch points, real parts in $(1.2615,\, 2.5679)$, all below $\sigma^{*}$, listed in
\texttt{data/zeros\_t5000.txt}. (The original scan started at $\sigma = 1.25$ without
one-step boundary padding, so $[1.26, 2.72]$ is the interior-certified window; a
padded re-check of $[1.25, 1.26) \times [0.3, 5000]$ locates one additional branch
point at $1.25435155 + 4642.048578\,i$, matching the expected strip count.) The mean
spacing is $8.3905$ against $2\pi/\log 2 = 9.0647$. The figures are produced by
\texttt{scripts/make\_figures.py}.

\emph{Density curve} (command \texttt{python -m primeleaf density}). Dominance
probabilities from $10^6$ random-phase samples over the primes up to $2 \times 10^4$,
for the first $200$ primes, with an analytic tail
$\frac{1}{2\pi}\sum_{p > p_0}(\log p)\,\pi p^{-2\sigma} f_{\mathrm{loc}}$ (the tail
never exceeds $0.001$):
\[
\begin{array}{c|cccccccc}
\sigma & 1.30 & 1.26 & 1.20 & 1.10 & 1.05 & 1.02 & 1.01 & 1.00 \\ \hline
D(\sigma) & 0.1162 & 0.1188 & 0.1223 & 0.1314 & 0.1372 & 0.1406 & 0.1421 & 0.1435
\end{array}
\]
with, at $\sigma = 1.30$, $q_2 = 0.623$, $q_3 = 0.148$, $q_5 = 0.042$, $q_7 = 0.017$.
The total density $D(1)$ was pinned by four independent seeds ($1.5 \times 10^6$
samples each): $0.14363, 0.14341, 0.14367, 0.14352$, mean $0.14356$, standard
deviation $0.00010$; we quote $D(1) = 0.1436$. Against the $T = 5000$ census,
$5000 \cdot D(1.26) = 594.2$ matches the $595$ branch points in $[1.26, 2.72]$ to
$0.14\%$, and $5000 \cdot D(1.30) = 581.2$ matches the $583$ branch points with
$\operatorname{Re} s \ge 1.30$ to $0.31\%$; at $T = 500$, $500 \cdot D(1.30) = 58.1$
matches the $59$ found in the earlier dedicated $t \le 500$ census.

\emph{Spacings} (\S\ref{sec:spacings}, command \texttt{python -m primeleaf spacings}).
From the $595$ ordinates, normalized to unit mean: coefficient of variation of the
raw gaps $0.2585$ (GUE: $0.422$; Poisson: $1$); smallest normalized gap $0.0948$ (the
pair $t = 3724.43,\ 3725.23$, at real parts $1.513$ and $1.358$); fraction below
$s = \tfrac12$ equal to $0.0808$ (GUE: $0.112$; Poisson: $0.393$); number variance
estimated on overlapping windows of length $L$ with step $L/4$:
$\Sigma^2(1) = 0.198$, $\Sigma^2(2) = 0.268$, $\Sigma^2(5) = 0.572$,
$\Sigma^2(10) = 0.701$, $\Sigma^2(20) = 1.061$, compared against exact GUE values
$(0.344, 0.416, 0.509, 0.579, 0.650)$ and Poisson $(1, 2, 5, 10, 20)$. With $595$
branch points and a census box truncated at $\operatorname{Re} s = 1.26$, these
long-range variance figures are preliminary.

\emph{Diffraction and slicing} (\S\ref{sec:spacings}, \S\ref{sec:slicing}, commands
\texttt{python -m primeleaf diffraction} and \texttt{python -m primeleaf slicing}).
The static structure factor $S(k) = \frac{1}{N}|\sum_j e^{ikt_j}|^2$ over the $595$
ordinates yields coherent $O(N)$ Bragg peaks at $k = \log n$ ($S = 473.9$, $325.7$,
$299.3$, $247.7$, $232.3$, $217.9$ for $n = 2, 12, 24, 4, 6, 48$, doubling within $2\%$
between the $T < 2500$ half-census and the full census) over a small-$k$ mean of
$0.082$ on $[0.02, 0.25]$. Dynamic programming in \texttt{primeleaf.slicing}
verifies Proposition~\ref{prop:slicingprime} for all $2 \le n \le 30$ and produces
Table~\ref{tab:slicing}.


\end{document}